%% file: main.tex
\documentclass[10pt,a4paper]{article}
\usepackage[hmargin=1in,vmargin=22mm]{geometry}
\usepackage{fancyvrb}
\usepackage{amsmath,amssymb,amsthm,booktabs,array,tikz}
\usepackage[colorlinks=true,linkcolor=blue,urlcolor=blue,citecolor=blue]{hyperref}
\usepackage[noabbrev,nameinlink]{cleveref}
\newtheorem{theorem}{Theorem}
\newtheorem{lemma}[theorem]{Lemma}
\newtheorem{proposition}[theorem]{Proposition}

\title{The largest square covered by six unit squares}
\author{%
  Chao Xu\thanks{Email: \texttt{thechaoxu@gmail.com}.}\qquad
  Yajie Zhao\thanks{Email: \texttt{yajiezhao8@gmail.com}.}\\[0.6em]
  \normalsize University of Electronic Science and Technology of China, Chengdu, China%
}
\date{}
\hypersetup{pdftitle={The largest square covered by six unit squares},pdfauthor={Chao Xu, Yajie Zhao}}
\begin{document}
\maketitle
\begin{abstract}
Covering a square whose side length is slightly greater than an integer with unit squares is a classical problem in discrete geometry~\cite{Soifer}.
Four unit squares suffice to cover a square of side length~$2$,
whereas nine are needed to cover a slightly larger square if the covering squares must remain parallel to the target.
We prove that six unit squares cannot cover a square of side greater than~$2$, even if each unit square may rotate and translate freely.
Together with Trevor Green's construction~\cite{FP},
our result shows that exactly seven unit squares are needed
to cover a square of side length $2+\varepsilon$ for all
sufficiently small $\varepsilon>0$.
This confirms a conjecture of D\'osa, L\'angi, and Tuza~\cite{DLT}.
Our proof combines a geometric case analysis with computer-assisted verification. We reduce the problem to eleven possible configurations, exclude nine using geometric inequalities, and rule out the remaining two through three computer-assisted checks.
\end{abstract}
\input{sections/introduction.tex}
\input{sections/preliminaries.tex}
\input{sections/classification.tex}
\input{sections/common-tools.tex}
\input{sections/early.tex}
\input{sections/pattern1-simple.tex}
\input{sections/pattern3-simple.tex}
\input{sections/conclusion.tex}
\appendix
\input{sections/running-checks.tex}
\bibliographystyle{abbrvurl}
\begingroup
\small
\bibliography{references}
\endgroup
\input{sections/z3-listing.tex}
\end{document}

%% file: sections/introduction.tex
\section{Introduction}
Four unit squares suffice to cover a square of side length~$2$.
Now suppose we increase the side length slightly. If the sides of the unit squares must remain parallel to those of the target square, at least nine unit squares are needed. 
To see this, consider the four corners, the four side midpoints, and the center of the target square.
Any two of these nine points differ by more than one in at least one coordinate.
Thus, a parallel unit square can cover at most one
of them. Nine unit squares arranged in a $3\times3$ grid are sufficient. How many unit squares can we save by allowing rotations?

Soifer introduced the general version of this problem in his papers on \emph{Cover-Up Squared}~\cite{SoiferI,SoiferII}.
For a positive integer $k$, let $\Pi(k)$ denote the minimum number of unit squares needed to cover a square of side length $k+\varepsilon$ for some $\varepsilon>0$~\cite{Soifer}.
Friedman and Paterson~\cite{FP} studied the problem from a different perspective by fixing the number of unit squares.
Let $S(n)$ be the supremum of the side lengths of squares that can be covered by $n$ closed unit squares.
Each unit square may rotate and translate freely. The unit squares may overlap and extend beyond the boundary of the target square. The two quantities are related by $\Pi(k)=\min\{n:S(n)>k\}$.

The $k\times k$ tiling and the area bound give $S(k^2)=k$.
Can one extra square increase the side length?
When $k = 2$ and $k = 3$, Januszewski~\cite{J} proved that $S(5)=2$ and $S(10)=3$. His key observation was that if a unit square intersects two parallel lines that are more than one unit apart, the sum of the lengths of the two line segments inside the square is less than one.
For $k=4$, Sriswasdi~\cite[Section~5]{Sriswasdi} proved that $S(17)=4$ by studying how much of the grid the unit squares can cover and estimating how much of their area must lie outside the target square.
Whether $S(k^2+1)=k$ holds for all integers $k\geq 5$ remains an open problem.
More generally, Karabash and Soifer~\cite[p.~37]{Bridge} conjectured that as $k\to\infty$, $\Pi(k)=k^2+\Theta(\sqrt{k})$.

For $k=2$, Trevor Green's construction~\cite{FP} shows that seven unit squares can cover a square of side length
strictly greater than~$2$, giving $S(7)>2$.
Together with the results above, this implies $6\leq \Pi(2)\leq 7$.
Thus, determining $\Pi(2)$ amounts to deciding whether six unit squares can cover a square of side length greater than~$2$.

D\'osa, L\'angi, and Tuza~\cite[Theorem~1.3]{DLT} gave an
alternative proof of $S(5)=2$ and further showed that in every
cover of a square of side length~$2$ by five unit squares,
at least one of the unit squares has sides parallel to those
of the target square.
They also conjectured that $S(6)=2$~\cite[Conjecture~1.1]{DLT}.
Our main result confirms this conjecture and extends their
geometric result to covers by six unit squares.

\begin{theorem}\label{thm:main}
Let $Q$ be a square of side length $L$, and let
$Q_1,\ldots,Q_6$ be six closed unit squares.
Each unit square may rotate and translate independently,
overlap with other unit squares, and extend beyond the
boundary of $Q$.
If $Q\subseteq\bigcup_{i=1}^{6}Q_i$, then $L\leq 2$. Moreover, if $L=2$, at least one of the six unit squares has sides parallel to those of $Q$. Consequently,
\[
    S(6)=2
    \quad\text{and}\quad
    \Pi(2)=7.
\]
\end{theorem}

Since four unit squares suffice to cover a square of side
length~$2$, Theorem~\ref{thm:main}, together with the known
construction for seven unit squares~\cite{FP}, gives $S(4)=S(5)=S(6)=2<S(7)$.
Consequently, we have $\Pi(2)=7$.
In other words, adding one or two unit squares to the original
four does not allow us to cover a larger square, whereas adding
three does. For all sufficiently small $\varepsilon>0$, covering
a square of side length $2+\varepsilon$ requires nine unit squares
if rotations are not allowed, but only seven if rotations are
allowed. Thus, allowing rotations reduces the minimum number
of unit squares from nine to seven.

Soifer's question grew out of a similar problem for equilateral
triangles~\cite{Soifer}. Conway and Soifer~\cite{ConwaySoifer} showed
that $k^2+2$ unit equilateral triangles can cover an equilateral
triangle of side slightly greater than~$k$. Baek and Lee~\cite{BaekLee}
proved that $k^2+1$ cannot suffice if the sides of the triangles must
be parallel to those of the target, with both upright and inverted
triangles allowed. At $k=2$, six triangles suffice even with this
restriction, whereas six squares cannot cover a larger square
even with unrestricted rotations.

For large positive integers $k$, a natural question is how many
additional unit squares, beyond the $k^2$ squares needed to cover
a square of side length $k$, are required to cover a square of
side length slightly greater than $k$. This number is
$\Pi(k)-k^2$.
If rotations are not allowed, exactly $2k+1$ additional unit
squares are needed. Soifer~\cite{Soifer} showed that allowing
rotations reduces this number to $o(k)$.
Karabash and Soifer later improved the upper bound to
$O(k^{2/3})$~\cite{KS06} and then to $O(k^{7/11})$~\cite{KS08}.
They conjectured that the number of additional unit squares
grows on the order of $\sqrt{k}$~\cite{Bridge}.

Another direction is to study the covering problem for an
arbitrary real side length $x$, rather than only for side
lengths slightly greater than an integer.
Since each unit square has area one, at least $x^2$ unit
squares are needed. The goal is to estimate the difference
between the minimum number of unit squares required and $x^2$.
Chung and Graham~\cite[Theorem~2]{CG09} obtained an upper bound
of $O(x^{(3+\sqrt{2})/7}\log x)$ on the number of additional
unit squares beyond $x^2$, and Wang, Dong, and
Li~\cite[Section~4]{WDL} improved this bound to $O(x^{5/8})$.
Chung and Graham later proposed an upper bound of $O(x^{3/5})$
by modifying a construction originally developed for packing
unit squares~\cite[Theorem~2]{CG20}.
However, Arslanov and Bui~\cite{AB} identified an error in
the angle calculation for that construction.

D\'osa, L\'angi, and Tuza~\cite[Theorems~1.2--1.4]{DLT}
studied the difference between covering an entire square
and covering only its boundary. For at most four unit squares,
the maximum side length is the same in both problems.
With five unit squares, however, the boundary of a square
of side length approximately $2.072$ can be covered, while
covering the entire square is possible only up to side
length~$2$. This distinction motivates the study of the
uncovered regions inside the target square.

Boonrit~\cite{Boonrit} studied the covering problem using
computational methods based on finite sets of points.
Our approach also starts with a finite set of points and uses
geometric properties to identify additional points that must
belong to the same unit square.
This is closely related to the problem of finding a smallest
square containing a given set of points~\cite{DGN}.
For a fixed orientation, the side length of such a square
is determined by the larger of the projection widths in
two perpendicular directions~\cite{Bae}.
In our setting, the positions of the points depend on the
placement of the other unit squares. We therefore estimate
these projection widths over ranges of possible positions
and orientations.

\paragraph{Proof outline.}
It suffices to show that any cover of $[0,2]^2$ by six unit
squares contains at least one square whose sides are parallel
to those of the target.
We consider the nine integer points of $[0,2]^2$ and assign
each point to a unit square containing it.
If none of the six squares is parallel to the target, each
can contain at most two of these points, which must be adjacent
on the unit grid. By considering the possible assignments
and using symmetry, we reduce the problem to eleven cases.

Nine of these cases are ruled out by geometric arguments
based on bounds on intersection lengths and triangle areas.
For the remaining two cases, we derive necessary geometric
conditions and use the solver Z3~\cite{Z3} to show that these
conditions cannot be satisfied.
We include the complete inputs for all three checks.

%% file: sections/preliminaries.tex
\section{Preliminaries}\label{sec:preliminaries}

\subsection{Reduction to a square of side two}
We take the sides of the target square as our coordinate directions.
A square is \emph{axis-parallel} if its sides are parallel to the coordinate
axes, and \emph{oblique} otherwise. All squares are closed. Throughout the
proof a square \emph{meets} a set if they have at least one point in common,
even if they only touch at an endpoint.

\begin{lemma}\label{lem:enlargement}
Every square of side $t<1$ is contained in an oblique unit square.
\end{lemma}
\begin{proof}
Choose two perpendicular directions making an angle $\theta$ with the
corresponding sides of the given square. Its projection onto each direction
has length $t(|\cos\theta|+|\sin\theta|)$. At $\theta=0$ this length is
$t<1$, so it is still less than one for all sufficiently small rotations.
Choose such a rotation that makes both directions oblique. Extend the two
projection intervals to length one. Their Cartesian product in the rotated
coordinates is the required square.
\end{proof}

Suppose that six unit squares cover a square of side $L>2$. Scaling by
$2/L$ gives a cover of $\mathcal Q=[0,2]^2$ by six squares of side less
than one. By \cref{lem:enlargement} we can enlarge each of them to an
oblique unit square without losing any covered point. Thus both assertions
about covers in \cref{thm:main} follow if we rule out a cover of
$\mathcal Q$ by six oblique unit squares. We assume such a cover exists
and derive a contradiction.

\subsection{The grid and the lengths we measure}
Let $\Gamma$ consist of the three rows $y=0,1,2$ and the three columns
$x=0,1,2$, restricted to $\mathcal Q$. We call $y=1$ the \emph{middle row}
and $x=1$ the \emph{central column}. The nine vertices are
$v_{ij}=(i,j)$ for $i,j\in\{0,1,2\}$. A \emph{grid edge} joins two
vertices at distance one. We call these vertices adjacent and refer to
them as a \emph{unit pair}. The four unit squares into which the grid
divides $\mathcal Q$ are its \emph{cells}.

Two distinct nonadjacent vertices are at least $\sqrt2$ apart.
This is the diameter of a unit square, attained only by opposite corners.
Two grid vertices at this distance form a diagonal of a cell. A unit
square having that diagonal would be the cell itself. Thus if an oblique unit square contains two grid vertices, they
must be adjacent. It cannot contain three, since no three grid vertices
are pairwise adjacent.

\paragraph{Chords, arms and gaps.}
The \emph{complete chord} of a square on a line is its intersection with
the entire line. We give an empty intersection or a single point length
zero. When counting coverage of a grid edge we count only the portion
of the chord on that edge. From a point in a square, its \emph{reach}
in a given direction is the distance one can travel in that direction
while remaining in the square. For a unit pair, an \emph{arm} is a
perpendicular reach from one endpoint, and an \emph{extension} is the
reach along the pair beyond an endpoint. For example, a square containing
$(0,0)$ and $(1,0)$ with forward extension $e$ contains $(1+e,0)$.

A \emph{gap} is a portion of a specified segment missed by the particular
squares under consideration. Other squares must cover it. A square
\emph{bridges} a gap if it covers that whole interval. If a square covers
an open interval, it also contains its endpoints by closedness. The same
argument applies to a finite union of squares, and to a point approached
by covered points inside a cell.

\paragraph{Counting covered length.}
Assign a nonnegative weight $w_I$ to each grid edge $I$. For a set $F$
write
\[
  \mu(F)=\sum_{I}w_I\,\operatorname{length}(I\cap F).
\]
We call this weighted length the \emph{mass} of $F$. Since a cover must
include every point of every edge, $\sum_i\mu(Q_i)\ge\mu(\Gamma)=\sum_I w_I$.
Overlaps can only increase this sum. Hence if upper bounds on the
individual masses add up to $\mu(\Gamma)$, one strict bound is enough
to rule out a cover. We call such an upper bound a \emph{capacity}.
When all weights are zero or one, the mass simply counts length on the
selected edges.

\subsection{Projection and area bounds}
Of the four outward unit normals of an oblique square, let $(c,s)$
be the one in the first quadrant. Then $c,s>0$, $c^2+s^2=1$, and $(-s,c)$ is a unit
normal to the adjacent side. In any local orthonormal coordinates $(X,Y)$
the square is the intersection of two strips
\[
 P\le cX+sY\le P+1,\qquad R\le -sX+cY\le R+1.
\]
The two boundary lines of each strip are called \emph{supporting lines}.
In particular, two points in the square differ by at most one in each
projection. Conversely, points fit in a unit square of this orientation
if the range of each projection has length at most one. One may take
$P,R$ to be the two minimum projections. When we reflect or rotate the
local axes we choose the normals anew.

\paragraph{Triangle bound.}
If a unit square contains a segment of length $H$ and a point at
perpendicular distance $U$ from its line, then
\begin{equation}\label{eq:triangle}
 HU\le1.
\end{equation}
Indeed, $HU$ is twice the area of the triangle they form. With two
vertices fixed, its signed double area is affine in the third vertex.
Every point of the square is a convex combination of its corners,
so some corner gives at least as large an absolute value. Repeating for all three vertices reduces the claim to
three corners of the unit square, which give double area at most one.
This argument also appears in~\cite[proof of Theorem~1.3, Case~2]{DLT}.

\begin{lemma}[Parallel chords]\label{lem:parallel}
If two horizontal or two vertical lines a unit apart meet an oblique
unit square, their complete chords have total length
\[
 \frac{c+s-1}{cs}=\frac{2}{1+c+s}<1.
\]
Consequently a square containing a unit pair misses both lines parallel
to the pair at distance one from it.
\end{lemma}
\begin{proof}
Take horizontal lines. The square has vertical span $c+s$. The distance
from its lowest point to the lower line and that from the upper line
to its highest point sum to $c+s-1$. This sum is less than both $c$ and
$s$, so each cut lies within a triangular corner of the square.
At distance $d$ from the extreme point the two parts of the chord have
lengths $ds/c$ and $dc/s$. Their sum is $d/(cs)$. Adding the two chords
gives the first formula, as in~\cite[p.~174]{J}. For the second, use
$(c+s)^2-1=2cs$ and $c+s>1$. The same calculation holds for vertical
lines. A chord through a unit pair already has length at least one,
which proves the last assertion (see also~\cite[Claim~2.1]{DLT}).
\end{proof}

\begin{lemma}\label{lem:side-gap}
An oblique unit square containing the center and $(0,1+\delta)$,
$\delta>0$, misses the bottom and right sides and the top-right
unit segment of $\mathcal Q$.
\end{lemma}
\begin{proof}
Every point on the right side and every bottom point $(x,0)$ with
$x\ge1$ is more than $\sqrt2$ from $(0,1+\delta)$. For $x<1$ a bottom
point would give double area $1+\delta(1-x)>1$ with the two given points,
contrary to \cref{eq:triangle}. On the top, $(x,2)$ gives double area
$1+\delta(x-1)>1$ when $x>1$. Finally, $(1,2)$ and the center form a
unit pair, so \cref{lem:parallel} excludes contact with $x=0$.
\end{proof}

\subsection{Notation for the estimates}
Set $\rho=\sqrt2-1$ and $K=139/100$. The diameter bound gives
$\rho$ as an upper bound on either extension of a unit pair. We use the
following functions to express the relations between arms and extensions:
\[
 \varphi(x)=\frac{x}{2-x},\quad g(x)=\frac{1-x}{1+x},\quad
 k(x)=\frac{2x}{1-x^2},\quad r(x)=xk(x),\quad
 f(x)=\frac{(1-x)^2}{2x},\quad \tau(x)=\frac{x^2}{2(1-x)}.
\]
On $[0,1]$ where defined, $k,r,\tau$ increase and $g,f$ decrease.
We use $f(0)=+\infty$ when taking an upper bound. The function $\varphi$
is increasing and convex on $[0,2)$ and has inverse
$\psi(t)=2t/(1+t)$ for $t\ge0$. Direct substitution gives
\[
 g(g(x))=x,\qquad g(1-x)=\varphi(x),\qquad
 f(1-x)=\tau(x),\qquad r(\rho)=f(\rho)=\rho.
\]
In particular $\min(r(x),f(x))\le\rho<5/12$ for $0<x<1$.
Two further identities used with perpendicular directions are
$k(g(x))=1/k(x)$ and $r(\varphi(x))=\tau(x)$ for $0<x<1$.
Convexity and $\varphi(0)=0$ also give
$\varphi(x)+\varphi(y)\le\varphi(x+y)$ when $x,y\ge0$ and $x+y<2$.
Indeed, for $x+y>0$ the first term is at most
$x\varphi(x+y)/(x+y)$, and the analogous bound holds for the second.
If $a=(1-c)/s=s/(1+c)$, then $c=(1-a^2)/(1+a^2)$,
$s=2a/(1+a^2)$ and $k(a)=s/c$. These identities let us express
the projection bounds without trigonometric functions.

%% file: sections/classification.tex
\clearpage
\section{Incidence patterns}\label{sec:classification}
Assign each grid vertex to one square that contains it. If several
squares contain the vertex, we can choose any one of them. A square
assigned two vertices gets a unit pair. We call a square assigned just
one vertex a \emph{singleton}, and one assigned no vertex \emph{unused}.
These terms describe the assignment only. For example, a singleton
may contain a second vertex assigned to another square.

The edges joining the assigned pairs have no common endpoints, so they
form a \emph{matching} in the grid. If $j$ squares are assigned pairs,
the assignment uses $j+(9-2j)=9-j$ squares. Thus $j$ is either three or
four. We identify assignments that differ only by a rotation or reflection
of the grid or a relabeling of the covering squares.

\input{figures/incidence-patterns.tex}

\begin{proposition}\label{prop:center-priority}
For every cover of $\mathcal Q$ by six oblique unit squares, we can
choose an assignment in \cref{fig:incidence-patterns} as follows.
\begin{enumerate}
\item[\textup{(I)}] Suppose some square containing the center can be removed while
the other five still cover all eight boundary vertices. Assign the
center alone to that square. This gives pattern $1,3$ or $10$.
\item[\textup{(II)}] Otherwise some boundary midpoint belongs to a unique
square $D$, which also contains the center. Rotate the grid so that this
midpoint is $v_{10}$. Assign this pair to $D$ and maximize the number of
pairs among the other five squares.

With two further pairs the possibilities are $0,2,4,5,6,7$.
If neither top edge is assigned as a pair, the pattern is $5,6$ or $7$,
and no top-corner singleton contains $v_{12}$.
With three further pairs the pattern is $8$ or $9$, and the unused
square does not contain the center.
\end{enumerate}
\end{proposition}
\begin{proof}
In case \textup{(I)} the boundary vertices form an eight-cycle. Four
pairs cover the cycle in alternating edges, giving pattern~10. Three
pairs leave one corner and one midpoint unmatched, since each edge
uses one of each. The shorter path between the two unmatched vertices
has length one or three. After removing these vertices, the remaining
paths each have an even number of vertices. At each end the first
vertex must be paired with its neighbor. Repeating this step fixes
all the pairs. This gives patterns 1 and 3.

If case \textup{(I)} fails, choose any square $D$ containing the center.
Some boundary vertex must belong to $D$ alone, since otherwise removing
$D$ would leave every boundary vertex covered. Only a midpoint can
share a square with the center. After the rotation the remaining path is
\[
 v_{00},\ v_{01},\ v_{02},\ v_{12},\ v_{22},\ v_{21},\ v_{20}.
\]
Number its edges from 1 to 6 in this order. The chosen indices cannot
be consecutive. Reversing the path corresponds to reflecting the grid,
so the complete list, with $13$ denoting edges 1 and 3, is
\[
\begin{array}{c|rrrrrr|rr}
\text{indices}&13&14&24&16&15&25&136&135\\
\text{pattern}&0&4&2&5&6&7&8&9
\end{array}
\]
If neither edge 3 nor edge 4 is chosen, the top midpoint is assigned
alone. Any top-corner singleton containing it could take it as a second
vertex, contrary to maximality. Finally, when three further pairs are
chosen, all boundary vertices are assigned without using the sixth
square. If that square contained the center, case \textup{(I)} would
apply.
\end{proof}

%% file: figures/incidence-patterns.tex
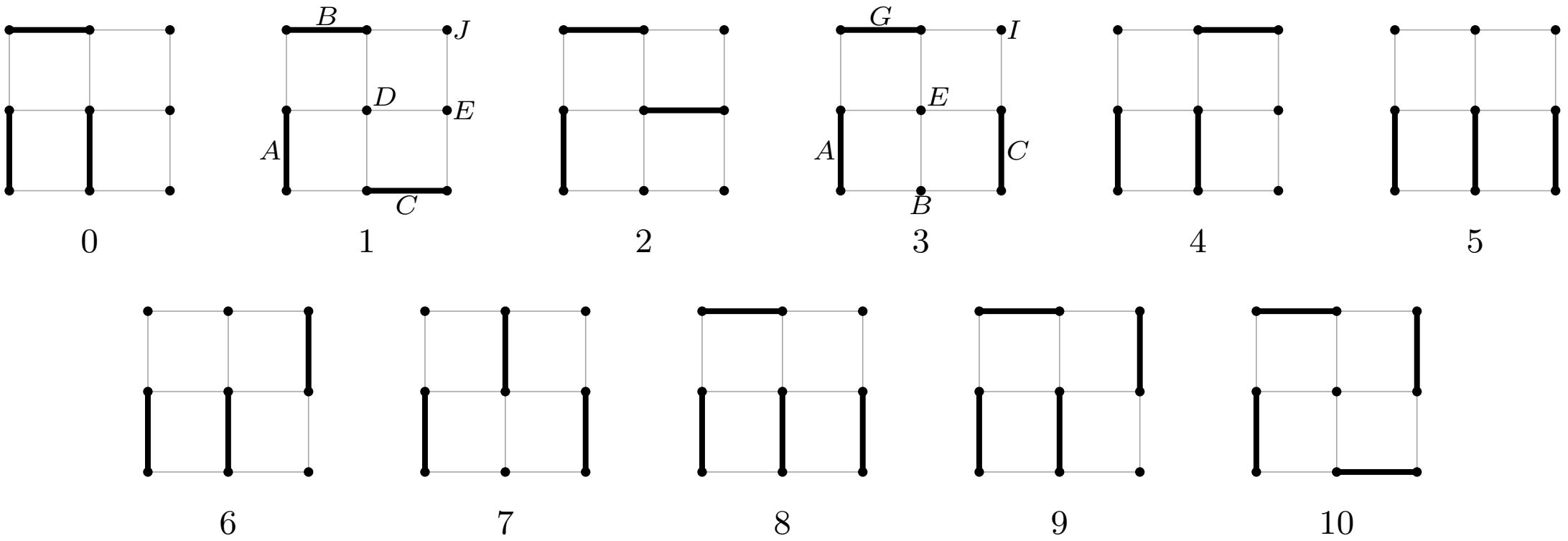
\begin{figure}[htbp]
\centering
\newcommand{\incidencepattern}[2]{%
  \begin{tikzpicture}[x=7.4mm,y=7.4mm,font=\scriptsize,
    every node/.style={inner sep=1.1pt}]
    \path[use as bounding box] (-.52,-.8) rectangle (2.55,2.48);
    \foreach \k in {0,1,2} {
      \draw[black!35,line width=.3pt] (\k,0)--(\k,2) (0,\k)--(2,\k);
    }
    \foreach \x in {0,1,2} {
      \foreach \y in {0,1,2} {\coordinate (v\x\y) at (\x,\y);}
    }
    \foreach \u/\v in {#2} {
      \draw[line width=1.5pt,line cap=round] (v\u)--(v\v);
    }
    \foreach \x in {0,1,2} {
      \foreach \y in {0,1,2} {\fill (v\x\y) circle[radius=1.25pt];}
    }
    \ifnum#1=1
      \node[left] at (0,.5) {$A$}; \node[above] at (.5,2) {$B$};
      \node[below] at (1.5,0) {$C$}; \node[above right] at (1,1) {$D$};
      \node[right] at (2,1) {$E$}; \node[right] at (2,2) {$J$};
    \fi
    \ifnum#1=3
      \node[left] at (0,.5) {$A$}; \node[above] at (.5,2) {$G$};
      \node[right] at (2,.5) {$C$}; \node[below] at (1,0) {$B$};
      \node[above right] at (1,1) {$E$}; \node[right] at (2,2) {$I$};
    \fi
    \node[font=\small] at (1,-.63) {#1};
  \end{tikzpicture}}
\setlength{\tabcolsep}{4pt}
\begin{tabular}{@{}cccccc@{}}
  \incidencepattern{0}{00/01,02/12,10/11} &
  \incidencepattern{1}{00/01,02/12,10/20} &
  \incidencepattern{2}{00/01,02/12,11/21} &
  \incidencepattern{3}{00/01,02/12,20/21} &
  \incidencepattern{4}{00/01,10/11,12/22} &
  \incidencepattern{5}{00/01,10/11,20/21}
\end{tabular}\par
\begin{tabular}{@{}ccccc@{}}
  \incidencepattern{6}{00/01,10/11,21/22} &
  \incidencepattern{7}{00/01,11/12,20/21} &
  \incidencepattern{8}{00/01,02/12,10/11,20/21} &
  \incidencepattern{9}{00/01,02/12,10/11,21/22} &
  \incidencepattern{10}{00/01,02/12,10/20,21/22}
\end{tabular}
\caption{Each thick edge is assigned to one square and each remaining vertex
to a separate square. Patterns 8--10 leave one square unused. The letters
name the six squares in patterns 1 and 3, the two cases requiring interior coverage.}
\label{fig:incidence-patterns}
\end{figure}

%% file: sections/common-tools.tex
\section{Geometric inequalities}\label{sec:tools}
\subsection{Three segments from a common point}
A square often has to cover part of a line on both sides of a point
and part of a perpendicular ray from the same point. The next inequality
bounds a weighted sum of these three lengths. The parameter $q$ allows
different weights on the three rays.

\begin{lemma}[Three rays]\label{lem:three-rays}
Let $1\le q\le K$, $\sigma=(2-\sqrt2)q$, $\omega=\sqrt2 q-1$ and $M=\sqrt2q$.
If a unit square contains $(-L,0),(R,0),(0,V)$ with $L,R,V\ge0$,
then $\sigma L+R+\omega V\le M$.
\end{lemma}
\begin{proof}
Exchange the axes and write $(h,u,d)=(V,R,L)$ for the right, upper and
lower reaches. Reflection across the horizontal axis interchanges $u,d$,
so we may take normals $(c,s),(-s,c)$ with $0\le s\le c$, and assign
weights $1,\sigma$ to $u,d$ in either order. Projections give
$ch+sd\le1$, $sh+cu\le1$ and $c(u+d)\le1$. For example, the first inequality
compares $(h,0)$ and $(0,-d)$ along $(c,s)$. The other two use
$(-s,c)$. These three inequalities and $h,u,d\ge0$ describe a bounded
polytope. We check both linear objectives
$\omega h+u+\sigma d$ and $\omega h+\sigma u+d$ at its vertices.
Since $\sigma,\omega\le1$, the origin contributes zero and the
axis intercepts have length $1/c$ and contribute at most $1/c\le M$.
To find the other vertices, first set $d=0$ or $u=0$ and make the
two remaining active bounds equalities. If all three coordinates are
positive, all three projection bounds must be equalities. This gives,
in the order $(h,u,d)$,
\[
 (1/c,(c-s)/c^2,0),\qquad((c-s)/c^2,0,1/c),\qquad(c,1/c-s,s).
\]
At $s=0$ or $s=c$ some vertices coincide.
At the first two vertices the weighted sum is at most
$M/c-\omega s/c^2$, since $\omega\le1$ and $M=1+\omega$.
This is at most $M$, as $1-c=s^2/(1+c)$ and
$Mcs/(1+c)\le M/(2+\sqrt2)=\rho q\le\omega$.
At the third vertex $u\ge d$ since $2cs\le1$, so the larger sum is
$1/c+\omega c-(1-\sigma)s$.
For $s>0$ the desired bound is equivalent to
$[s/(1+c)](1/c-\omega)\le1-\sigma$. Both factors increase as the angle
runs from $0$ to $\pi/4$, where their product is
$\rho(\sqrt2-\omega)=1-\sigma$. At $s=0$ the bound is equality.
\end{proof}

\subsection{A square containing a unit pair}
For an oblique unit square containing $O=(0,0)$ and $P=(1,0)$, choose
normals $(c,s),(-s,c)$ with $c,s>0$ and set
$t=s/c$, $\alpha=(1-s)/c$, $\beta=(1-c)/s$.
The projections of $O,P$
onto the first normal are $0,c$ and those onto the second are $0,-s$.
Thus a unit interval on the first axis has lower endpoint between
$c-1$ and zero, while one on the second axis has upper endpoint between
zero and $1-s$. Write the two intervals as $[-sz,1-sz]$ and $[ch-1,ch]$, where
$0\le z\le\beta$ and $0\le h\le\alpha$.
Intersecting these strips with $x=0$, $x=1$ and $y=0$ gives
the upper reaches $H_0,H_1$ at $O,P$ and the extension $e$ beyond $P$. Explicitly,
\begin{equation}\label{eq:pair-parameters}
 H_0=h,\qquad H_1=\beta-z,\qquad
 e=\min\{t(\beta-z),(\alpha-h)/t\}.
\end{equation}
For instance, at $P$ the first strip gives $c+sH_1\le1-sz$.
For a point $(1+e,0)$ the two strips give $ce\le1-c-sz$ and
$se\le1-s-ch$, which explains the minimum in the formula.
The lower reaches at $O,P$ are $z,\alpha-h$. Also $\alpha=g(\beta)$, so
$1-\alpha=\beta(1+\alpha)$.

\input{figures/pair-geometry.tex}

\begin{lemma}[Pair bounds]\label{lem:pair}
For an oblique unit square with a horizontal unit pair and reaches as in
\cref{eq:pair-parameters},
\begin{align}
 H_0+H_1+Ke&<1,\label{eq:pair-K}\\
 \sqrt2H_0+H_1+(1+\sqrt2)e&\le\sqrt2,\label{eq:pair-sqrt}\\
 H_0+(1+\sqrt2)e&\le1,\qquad H_1+\sqrt2e\le1.\label{eq:pair-single}
\end{align}
The strict bound also holds with the complete vertical chord at $O$
and either vertical arm at $P$ in place of $H_0,H_1$.
\end{lemma}
\begin{proof}
We first explain why we can include the lower arm at $O$.
For the complete chord at $O$ and the upper arm at $P$ the sum is
$(h+z)+(\beta-z)=h+\beta$. Reflection handles the lower arm.
We prove the two weighted estimates together, using $A=1$ for the
first and $A=\sqrt2$ for the second. For $A\ge1$, \cref{eq:pair-parameters} gives $\alpha-h\ge te$ and
$\beta\ge e/t$. Hence
\[
 A-Ah-\beta=A(\alpha-h)+\beta[A(1+\alpha)-1]
 \ge e\left(At+\frac{A(1+\alpha)-1}{t}\right).
\]
For $A=1$ the coefficient is $t+1/s-1$.
By Cauchy--Schwarz, $\sqrt{1+t^2}\ge(3+\sqrt7\,t)/4$, so
$t+1/s=t+\sqrt{1+t^2}/t\ge\sqrt3+\sqrt7/4>1+K$.
If $e=0$, use $h+\beta\le\alpha+\beta=1-\alpha\beta<1$.
For $A=\sqrt2$, substitute $\alpha=\sqrt{1+t^2}-t$ and use
$\sqrt{1+t^2}\ge(1+t)/\sqrt2$. The coefficient is at least
$1+\sqrt2+\sqrt2(t-1)^2/t$. This proves the two joint bounds.
For \cref{eq:pair-single}, apply \cref{lem:three-rays} at $q=1$ to
$(L,R,V)=(0,1+e,H_0)$ at $O$, then to $(e,1,H_1)$ with reversed horizontal
axis at $P$.
\end{proof}

\paragraph{Consequences for a long arm.}
If one of the same-side arms is at least $1-x$ with $0\le x<1$, the other
is at most $g(1-x)=\varphi(x)$, since their upper bounds $\alpha,\beta$
are exchanged by $g$. Either horizontal extension is at most
$f(1-x)=\tau(x)$, since the chord has length at most both
$1/c=1+f(\alpha)$ and $1/s=1+f(\beta)$. Every extension is also at most $\rho$ by diameter.

\subsection{Squares covering a gap}
In local coordinates from a corner, a square containing the origin
and a point high on $x=1$ can reach only a short distance to the
right on $y=1$. The following estimate quantifies this restriction.
\begin{lemma}\label{lem:corner-bridge}
Suppose an oblique unit square contains $(0,0),(1,1-u)$, where
$0\le u\le1$. Each point $(x,1)$ of the square has $x\le\varphi(u)$.
If it also contains $(1,y),(0,j)$, then $j\le y+\varphi(u)$.
\end{lemma}
\begin{proof}
For a first-quadrant unit normal $(c,s)$, the first projection gives
$c+s(1-u)\le1$. Thus $a=(1-c)/s\ge1-u$ and
$(1-s)/c=g(a)\le\varphi(u)$. The bounds follow from
$cx+s\le1$ and $s+c(j-y)\le1$, respectively.
\end{proof}

Another possibility is that a square contains one endpoint of a grid
edge and meets the perpendicular line through the other endpoint
without containing that endpoint. We need to count lengths on both
perpendicular lines.
\begin{lemma}\label{p3:gap-capacity}
Let an oblique unit square contain $(1,0)$, meet the positive vertical
axis, and exclude the origin. Denote its four reaches from $(1,0)$ by
$h_L,h_R,d,u$ (left, right, down, up), and its lengths on the left and
top sides of $[0,1]^2$ by $\ell,T$. Put $q=K$, $p=\rho q$, $\omega=\sqrt2q-1$ and $M=p+q$. Then
\[
 h_L+h_R+u+\ell<2,\qquad \ell+T<1,\qquad
 p h_L+h_R+\omega d+q(u+\ell)+pT\le M .
\]
\end{lemma}
\begin{proof}
Write the projection intervals on $(c,s),(-s,c)$ as $[L,L+1],[V-1,V]$.
The point $(1,0)$ has second projection $-s$ and some point
$(0,y)$ with $y>0$ has second projection $cy$. Hence the second
interval contains zero and $0<V\le1-s$. The first interval contains
$c$ but excludes zero, so $L>0$. Moreover $L\le sy$ and $cy\le V$.
Thus $0<L\le sV/c$.
Put $t=s/c$, $\xi=L/c$, $v=V/c$ and $r=h_R$. Intersecting the strips
with $y=0$, $x=0$ and $x=1$ gives
\[
 h_L=1-\xi,\quad r\le\xi+(1-c)/c,\quad
 d=(1-s-V)/c\ge tr,\quad \ell=v-\xi/t .
\]
For the left edge, the possible heights run from $L/s=\xi/t$ to
$V/c=v<1$. At $(1,-d)$ the lower boundary of the second strip
is reached first, since $cL\le sV$ and $c^2+s^2=1$.
The inequality $d\ge tr$ follows from $s(1+r)\le1-V$.
If $T>0$, the two horizontal chords give $1-\xi+r+T<1$ by \cref{lem:parallel}.
Thus $T\le\xi$ in all cases. Since $0\le\xi\le tv$, we obtain
$\ell+T\le\max(1,t)v<1$, because $v\le(1-s)/c<1$ and $tv\le s/(1+s)<1$.

We next bound the amount by which the rightward reach can compensate
for the missing part of the bottom edge.
Let $W=c+s$, $H=W-1$ and $k_0=\min(1,t)$. The horizontal span is $W$,
so $r\le H$. If $s\le c$, then $sH-(1-c)=(c-s)(1-c)\ge0$, giving
$r-\xi\le tH$. Together with the horizontal chord bound for $T>0$, this yields
$r-\xi+T\le k_0H$. Also $r-d\le(1-k_0)H$.
By \cref{lem:parallel}, $d+u+\ell\le2/(1+W)$.
For $t\ge1$ we have $r-\xi-d\le0$. For $t\le1$, $d\ge tr$ gives
$r-\xi-d\le(1-t)(r-\xi)\le t(1-t)H\le H/4$.
In either case $r-\xi-d<H/(1+W)$, proving $h_L+r+u+\ell<2$.
Since $q-\omega=1-p$, the weighted mass minus $M$ is
\[
 p(r-\xi+T)+(1-p)(r-d)-q(1-d-u-\ell)
 \le pH-qH/(1+W)\le0.
\]
Indeed, the first two terms are at most
$[pk_0+(1-p)(1-k_0)]H\le pH$ because $1/2\le p\le1$.
For the last inequality use $W\le\sqrt2$ and $p=q/(1+\sqrt2)$.
\end{proof}

%% file: figures/pair-geometry.tex
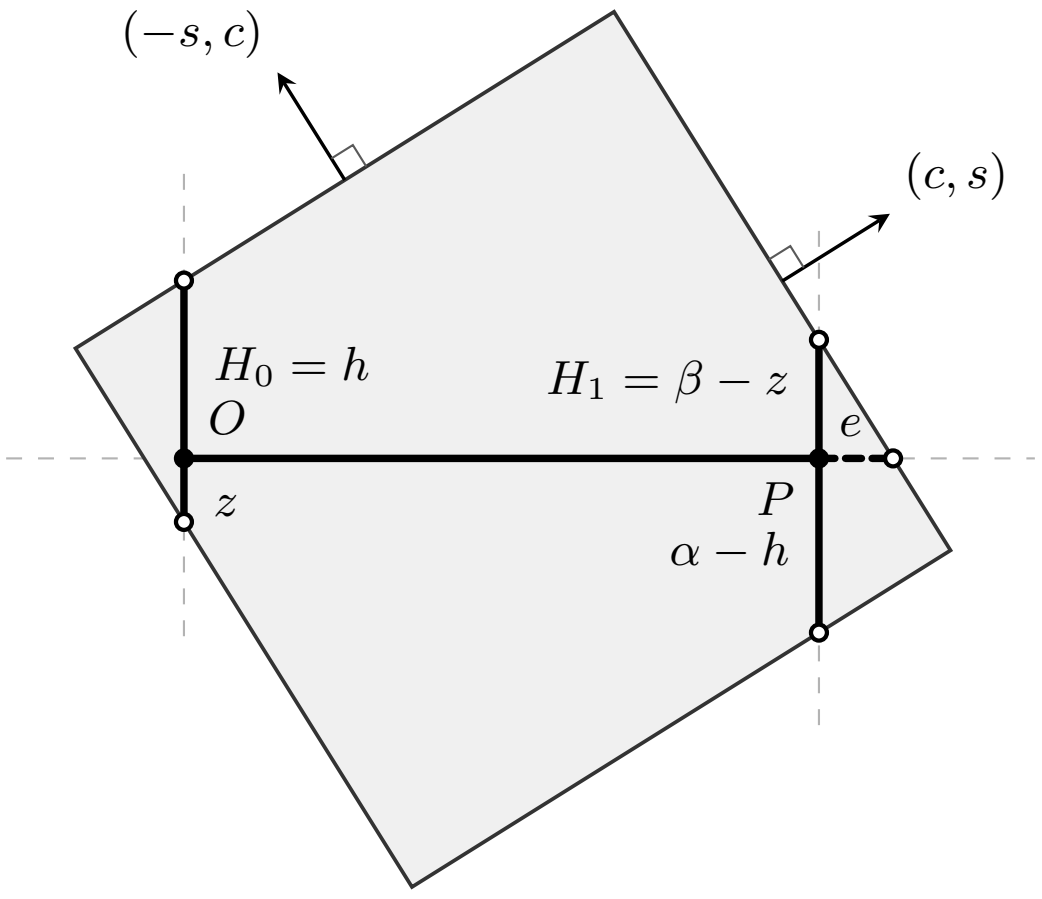
\begin{figure}[htbp]
\centering
\begin{tikzpicture}[x=4.2cm,y=4.2cm,font=\small,>=stealth,
    sq/.style={fill=black!6,draw=black!80,line width=0.7pt},
    chord/.style={line width=1.4pt,line cap=round},
    ext/.style={line width=1.4pt,line cap=round,densely dashed},
    guide/.style={gray!60,thin,dashed}
    ]
  \draw[guide] (-0.28,0) -- (1.34,0);
  \draw[guide] (0,-0.28) -- (0,0.46);
  \draw[guide] (1,-0.42) -- (1,0.36);

  \filldraw[sq] (0.3591,-0.6748) -- (1.2072,-0.1448)
             -- (0.6773,0.7032) -- (-0.1708,0.1733) -- cycle;

  \coordinate (M1) at (0.9422,0.2792);
  \draw[->,line width=0.65pt] (M1) -- ++(0.1696,0.1060)
    node[above right=-1pt] {$(c,s)$};
  \draw[thin,black!65] (M1) ++(-0.0212,0.0339) -- ++(0.0339,0.0212) -- ++(0.0212,-0.0339);

  \coordinate (M2) at (0.2533,0.4383);
  \draw[->,line width=0.65pt] (M2) -- ++(-0.1060,0.1696)
    node[above left=-1pt] {$(-s,c)$};
  \draw[thin,black!65] (M2) ++(0.0339,0.0212) -- ++(-0.0212,0.0339) -- ++(-0.0339,-0.0212);

  \draw[chord] (0,0) -- (1,0);
  \draw[ext] (1,0) -- (1.1167,0);
  \filldraw[fill=white,draw=black,line width=0.8pt] (1.1167,0) circle (1.5pt);
  \node at (1.05,0.052) {$e$};

  \draw[chord] (0,-0.1000) -- (0,0.2800);
  \filldraw[fill=white,draw=black,line width=0.8pt] (0,0.2800) circle (1.5pt);
  \filldraw[fill=white,draw=black,line width=0.8pt] (0,-0.1000) circle (1.5pt);
  \node[right=2pt] at (0,0.145) {$H_0=h$};
  \node[right=2pt] at (0,-0.075) {$z$};

  \draw[chord] (1,-0.2743) -- (1,0.1867);
  \filldraw[fill=white,draw=black,line width=0.8pt] (1,0.1867) circle (1.5pt);
  \filldraw[fill=white,draw=black,line width=0.8pt] (1,-0.2743) circle (1.5pt);
  \node[left=2pt] at (1,0.12) {$H_1=\beta-z$};
  \node[left=2pt] at (1,-0.145) {$\alpha-h$};

  \fill (0,0) circle (1.9pt) node[above right=1pt] {$O$};
  \fill (1,0) circle (1.9pt) node[below left=1pt] {$P$};
\end{tikzpicture}
\caption{The arms of a unit square containing the horizontal pair
$O=(0,0)$ and $P=(1,0)$, as in \cref{eq:pair-parameters}.
The vertical chord at $O$ has length $H=h+z$. The dashed segment of
length $e$ extends $OP$ beyond $P$.}
\label{fig:pair-geometry}
\end{figure}

%% file: sections/early.tex
\section{Eliminating nine patterns}\label{sec:early}
We continue to assume that the six covering squares are oblique.
When we rule out an assignment by bounding covered lengths, the
argument applies even if the squares contain other vertices as well.
We can therefore rule out a new case by reassigning vertices to
obtain a pattern already excluded.

\subsection{Patterns 0, 2 and 4: weighted lengths on the grid}
For each of patterns $0,2,4$ in \cref{fig:incidence-patterns}, we choose
weights that limit how much each square can contribute to the cover.
We call the weight per unit length on an edge its density. Put
\[
 p=1/3,\quad b=\sqrt2p,\quad q=p+b,\quad
 r=2-\sqrt2,\quad t=\rho r,\quad Q=r+b.
\]
Write $ij$ for $v_{ij}$. Read each pair of densities from left to
right on a row or from bottom to top on a column. For instance, in
pattern~0 the edges $00$--$10$ and $10$--$20$ have densities $1$ and
$b$. The last two rows give upper bounds on individual masses. In
each row the squares are ordered by their first assigned vertex in
lexicographic order.
\begin{center}\small
\begin{tabular}{l|ccc}
pattern & $0$ & $4$ & $2$\\\hline
$y=0,1,2$ & $(1,b),(1,p),(0,p)$ & $(1,b),(1,p),(1,0)$ & $(1,b),(1,0),(0,t)$\\
$x=0,1,2$ & $(0,K),(0,q),(\rho,q)$ & $(0,q),(0,q),(\rho,q)$ & $(0,K),(p,Q),(r,Q)$\\\hline
pair capacities & $1,K,1$ & $1,1,q$ & $1,K,Q$\\
singleton capacities & $b+\rho,p+q,p+q$ & $1+q,b+\rho,p+q$ & $1+p,b+r,t+Q$
\end{tabular}
\end{center}
In each column the six capacities add up to the sum of the twelve
densities. We will verify these bounds and show that the square assigned
$00,01$ contributes strictly less than its capacity. This makes the
total mass too small to cover $\Gamma$.

\paragraph{Pairs.} In the notation of \cref{lem:pair}, the following forms
are at most one, with the first strictly smaller:
\[
 A=H_0+H_1+Ke,\quad
 B=H_0+H_1/\sqrt2+(1+1/\sqrt2)e,\quad C=H_0+(1+\sqrt2)e.
\]
For a boundary pair take the corner as the first endpoint. The assigned
edge has weight zero. By \cref{lem:parallel} the square misses the
opposite parallel grid line one unit away. Only the two inward arms
and the extension beyond the midpoint contribute. For example, the
pair $00,01$ in pattern~0 contributes $H_0+H_1+Ke<1$.
For every boundary pair, the two arm weights are at most its listed
capacity and the extension weight is at most $K$ times that capacity.
This follows from $q,Q\le K$, $p,t\le K^2$ and $1\le qK$.
The required strict bounds follow by multiplying $A$ by the capacity.

For the pair containing the center, take the boundary midpoint as $O$
and the center as $P$ in \cref{eq:pair-parameters}. Choose the side of
the pair with the larger arm weights as the positive side. The arms
at $O$ have lengths $h,z$ and those at $P$ have lengths
$\beta-z,\alpha-h$. Multiplying by the four corresponding densities
and adding the extension gives
$p\alpha+D\beta+(D-p)h+uz+ve$, where $(D,u,v)$ is
$(1,b-1,q)$ for patterns $0,4$ and $(Q,r-Q,1)$ for pattern $2$.
In both cases $u\le0$ and $v\le K(D-p)$. Since $\alpha+\beta<1$
and $h+\beta+Ke<1$ by the complete-chord bound in \cref{lem:pair},
the mass is at most $p(\alpha+\beta)+(D-p)(h+\beta+Ke)<D$.

\paragraph{Corner singletons.}
The capacity is always the sum of the two incident densities. If both
reaches along the two sides are at most one, each direction contributes at most
its incident density. Indeed the reachable inner segment has at most
that density, and meeting its line makes the two chords total less
than one by \cref{lem:parallel}. Otherwise orient the unit pair from the
corner to its neighbor along the longer of these two reaches. After subtracting the
mass of their common segment and dividing by the other incident density,
the arms and extension are bounded by the following forms:
\[
\begin{array}{c|ccccc}
 (\text{pattern},\text{corner}) &(0\text{ or }4,20)&(2,20)&(0,22)&(2,22)&(4,02)\\\hline
 \text{horizontal pair}& C&B&A&A&A\\
 \text{vertical pair}& B&C&A&C&A
\end{array}
\]
For instance, at $20$ in pattern $2$ the remainders are
$rH_0+pH_1+e\le rB$ and $bH_0+Qe\le bC$.

\paragraph{Midpoint singletons.}
There are two types to consider. The singleton is $21$ in patterns
0 and 4, and $10$ in pattern 2. Move the assigned midpoint to the origin with the $x$-axis pointing
inward. Choose positive $y$ toward the heavier boundary segment.
The two segments on $y=0$ have densities $p,a$. The upper and lower
segments on $x=0$ have densities $w,c_0$, and those on $x=1$ have
densities $w,0$. On $[0,1]\times\{\pm1\}$ the densities are bounded by
$d_+,d_-$, respectively. The remaining segments are unreachable by diameter.
We can use the following upper bounds in all cases:
\[
\begin{array}{c|ccccc}
\text{midpoint}& a&w&c_0&d_+&d_-\\\hline
21&1&q&\rho&p&b\\
10&Q&1&b&0&r
\end{array}
\]
Our goal is to bound the mass by $p+w$ in each row. Let $h,u,d$ denote the reaches to the right, up and down. We
distinguish whether the square reaches $x=1$ along the middle line,
elsewhere, or nowhere. We write $z_+=\max(z,0)$ for the positive part of a real number $z$.

\smallskip\noindent\emph{The pair is present.}
If $h\ge1$, the horizontal unit pair misses both outer lines. Its complete
vertical chord $H$ at the origin and upper arm $J$ at the other endpoint
give mass at most $p+w(H+J)+ae<p+w$, since $a\le Kw$ and $c_0\le w$.

\smallskip\noindent\emph{The square reaches the line away from the pair.}
If $h<1$ but the square meets $x=1$, its two vertical chords total less
than one. Write $T_-$ for its bottom chord, zero if absent. The square
meets at most one of $y=\pm1$ by diameter. The counted length along
$y=0$ is at most $h<1$, and if a second row is met, the two chords
have total length less than one by \cref{lem:parallel}. A weight of
$p$ therefore suffices everywhere except possibly on the bottom
chord. This gives the horizontal bound $p+(d_--p)_+T_-$.
The vertical mass is at most $w-(w-c_0)d$. If $T_->0$, then $d>1/2$.
Indeed, reflect the bottom upwards and write the projection intervals on
$(c,s),(-s,c)$ as $[P-1,P],[S-1,S]$. Reaching height one gives
$sP+cS\ge1$ and $P,S\le1$, hence $P/s\ge1/(1+c)$ and $S/c\ge1/(1+s)$.
Their minimum is $d$, so $d>1/2$. Since $T_-<1$ and
$2(d_--p)_+\le w-c_0$ in both rows, the extra horizontal mass is
at most the loss $(w-c_0)d$ in vertical mass.

\smallskip\noindent\emph{The square misses $x=1$.}
First suppose that it also misses both lines $y=\pm1$. The three-ray bound
(\cref{lem:three-rays} with its parameter one) gives
\[
 ph+wu+c_0d\le(p/\rho)[\rho h+u+(1-\rho)d]+(w-p/\rho)u\le p+w,
\]
using $c_0\le\sqrt2p$, $w\ge p/\rho$ and $u\le1$.
Here the three-ray inequality is applied with $(L,R,V)=(d,u,h)$.

Next suppose an outer endpoint belongs to the square. In applying
the pair estimates, use that endpoint as $O$ and the assigned
midpoint as $P$.
If $(0,1)$ belongs to the square, the mass beyond $w$ is
$d_+H_0+pH_1+c_0e\le pA$ at $21$ or $p(H_1+\sqrt2e)\le p$ at $10$.
At $(0,-1)$ the mass beyond $c_0$ is $d_-H_0+pH_1+we
\le rwB\le p+w-c_0$.

It remains to consider contact with $y=1$ or $y=-1$ away from the
endpoints $(0,\pm1)$. Only one of these lines can be met. Reflect
the picture if necessary so that the contact is above the origin,
carrying the weights along with the reflection. Keep the orientation
fixed and use the intervals $[P-1,P],[S-1,S]$ as before.
Reaching the upper line requires $sP+cS\ge1$. Since the contact is to
the right of $(0,1)$, we have $P\ge s$ and $S\le c$.
Thus the translations to consider lie in the triangle $s\le P\le1$, $(1-sP)/c\le S\le c$. There
\[
 h=(1-S)/s,\qquad u=S/c,\qquad
 d=\min\{(1-P)/s,(1-S)/c\},\qquad T=(sP+cS-1)/(cs),
\]
where $T$ is the upper chord, with endpoints $(c-S)/s,(P-s)/c$ in $[0,1]$.
Only the minimum in $d$ changes formula. The line
$c(1-P)=s(1-S)$ divides the triangle into regions on each of which
the weighted sum of these four lengths is affine. Its maximum occurs
at a vertex of one of these regions. The dividing line cannot meet
$P=1$, since that would require $S=1>c$. All possible maximizing
vertices therefore lie on $sP+cS=1$ or on $S=c$. On the first edge
$T=0$ and the three-ray estimate applies. On the second $u=1$ and
the pair estimate applies. We bound only the four indicated lengths
at these translations, so contact with $x=1$ there causes no problem.
This completes the mass bounds for all three patterns.

\subsection{Pattern 10: four pairs around the boundary}
Number the corner pairs of pattern~10 clockwise from the left side,
starting with $v_{00}v_{01}$ at index zero.
Let $h_i,k_i$ be the inward arms at the corner and midpoint and $e_i$
the extension past the midpoint. Indices are modulo four. By
\cref{lem:pair},
\[
 h_i+k_i+Ke_i<1,\qquad k_i+\sqrt2e_i\le1,\qquad e_i\le\rho.
\]
On the middle row the top and bottom pairs contribute nothing by
\cref{lem:parallel}. The left and right pairs cover lengths $k_0,k_2$
from the two ends. Applying the same argument to the central column
and including the endpoints by closedness, we see that the other
two squares $P,Q$, with $v_{11}\in P$, must together cover the four
segments from the center to
$L=(k_0,1)$, $U=(1,2-k_1)$, $R=(2-k_2,1)$ and $B=(1,k_3)$.

Number the sides in the same order as the pairs. On side $i$ the
square assigned to that side covers length $1+e_i$ from its corner.
The next square covers $h_{i+1}$ from the other end. Put
$g_i=1-e_i-h_{i+1}$. If $g_i>0$, only $P,Q$ can cover the open
gap $G_i$ of length $g_i$. If $g_i\le0$, call the side \emph{full}.
In that case
\[
 e_i>k_{i+1}+e_{i+1},\qquad k_{i+1}\le\varphi(e_i).
\]
Indeed $h_{i+1}\ge1-e_i$ and the pair coordinates give
$k_{i+1}\le g(h_{i+1})$. The gaps on consecutive sides run from
the midpoint toward the next corner. Opposite gaps are too far apart.
Points in two adjacent gaps have doubled triangle area greater than
one with every point on the opposite central arms, including $v_{11}$.
For example, for $(1+a,2),(2,1-b)$ with $0<a,b<1$, the doubled areas
with $(x,1)$, $x\le1$, and $(1,y)$, $y\le1$, are respectively
$1+ab+(1+b)(1-x)$ and $1+ab+(1-a)(1-y)$.
Thus $P$ meets at most one gap. If $Q$ covers two whole adjacent gaps,
their extreme endpoints give
\[
 (1-e_i)^2+(2-h_{i+2})^2\le2
 \quad\Longrightarrow\quad e_i>1-h_{i+2}>e_{i+2}+k_{i+2}.
\]
The first inequality follows from the diameter bound. The implication uses $(1-z)^2+(1+z)^2>2$ for $z=1-h_{i+2}>0$.

\paragraph{Zero, four or three gaps.}
Four full sides would give $e_0>e_1>e_2>e_3>e_0$. Four gaps are
also impossible, since $P$ meets at most one and $Q$ at most two.
With three gaps, rotate so that side~0 is full. Square
$Q$ covers two entire adjacent gaps, $P$ the third and the central arm
ending at $L$. If $Q$ covers $G_1,G_2$, the two horizontal chords of $P$
give $g_3+1-k_0<1$, hence $e_3>1-h_0-k_0>e_0>e_1>e_3$.
If $Q$ covers $G_2,G_3$, they give $e_1>1-h_2-k_0>e_2+k_2-k_0$,
whereas $e_2>e_0+k_0>e_1+k_1+k_0$.

\paragraph{Two opposite gaps.}
Let the gaps be $G_1,G_3$. Neither square can meet both, so each of
$P,Q$ covers one of them. A square covering $G_i$ has a horizontal chord of
length at least $g_i$ there, so its middle chord has length at most
$1-g_i$. Together they must cover the interval from $L$ to $R$, hence
$2-k_0-k_2\le2-g_1-g_3$. Thus
$e_1+e_3\ge2-h_0-k_0-h_2-k_2>e_0+e_2$, contradicting the two full sides.

\paragraph{Two adjacent gaps.}
Take the gaps to be $G_1,G_2$ and set $k=k_0\le\varphi(e_3)\le
\varphi(\rho)<4/15$. If $Q$ meets both gaps, $P$ contains $L,B$.
It misses the right side by diameter and the top gap by the following
area bound. If $k\le\varphi(e)$, $l\le1-\sqrt2e$ and $0<e\le\rho$,
then $(k,1),(1,l)$ and any $(1+\delta,2)$ with $\delta\ge0$ span
a triangle with doubled area at least
\begin{equation}\label{eq:early-triangle-excess}
 (1-k)(2-l)\ge(1-\varphi(e))(1+\sqrt2e)
 =1+\frac{e[(2\sqrt2-1)-2\sqrt2e]}{2-e}>1 .
\end{equation}
Here $e=e_3>0$ and $l=k_3$.
Hence $Q$ covers both whole gaps, giving $e_1>e_3>e_0>e_1$.
We have shown that neither $P$ nor $Q$ meets both gaps. Denote the
one covering the top gap by $T$ and the one covering the right gap
by $S$. Since $S$ meets the right side, $L\in T$. Its distance from the
top endpoint $(2-h_2,2)$ implies $h_2\ge1-k$, whence
$e_2\le\tau(k)$ by the pair coordinates. A top-gap point is too far from
$L$ if $k=0$. For $k>0$ the area of the triangle with $L,(1+\delta,2)$
excludes $(1,y)$ from $T$ for $y\le y_*:=1-k/(1-k)$, since
its doubled area is $(1-k)(2-y)+\delta(1-y)>1$.
Now $e_3\ge2k/(1+k)>k/(1-k)$, so $k_3<y_*$. The vertical chords
of $S$ cover $[k_3,y_*]$ and $G_2$, giving
$y_*<h_3+k_3+e_2<1-e_3+e_2$. This would require
\[
 \frac{k}{1-k}>e_3-e_2\ge\frac{2k}{1+k}-\frac{k^2}{2(1-k)}
 >\frac{k}{1-k},
\]
where the last inequality follows from $2-7k-k^2>0$ for $k<4/15$.

\paragraph{One gap.}
Suppose only $G_3$ is present. Then $k_1\le\varphi(e_0)<4/15$, so the square
$T$ containing $U$ misses the bottom. The other square covers $G_3$
and contributes at most $1-g_3$ to the middle row, leaving $T$ at least
$2-k_0-k_2+g_3-1=2-h_0-k_0-e_3-k_2>1+k_1+(K-1)e_0$,
by the three full-side inequalities. The distance from $U$ to the
middle row is $1-k_1$. Multiplying the length bound by this distance
gives double area greater than one. Indeed, it suffices that
$(K-1)e_0(1-k_1)\ge k_1^2$, which follows from $e_0>0$, $e_0\ge2k_1/(1+k_1)$, and
$2(K-1)(1-k_1)>k_1(1+k_1)$ for $0\le k_1<1/3$.
This excludes pattern~10.

\subsection{Patterns 5, 6 and 7: gaps on the two sides}
The square at the top midpoint must cover both a long interval on the
top side and a point on the central column. We first give a numerical
bound that makes these two requirements incompatible.
\begin{lemma}\label{lem:interval-triangle}
Let $0<a\le\rho$, write $k=k(a)$, $S=a+g(a)$ and $0\le e\le ka$.
An interval of length $\Delta(a,e)=2-\varphi(ke)-\varphi(S-ke)$ and a point
at perpendicular distance $1-e$ from its line cannot lie in a unit square.
\end{lemma}
\begin{proof}
Write $D(S,x)=2-\varphi(x)-\varphi(S-x)$. By convexity of $\varphi$,
$D$ increases with $x$ on $[0,S/2]$ and decreases with $S$.
Since $S=(1+a^2)/(1+a)$ decreases on $[0,\rho]$, $k$ increases,
and $ke\le\rho\le S/2$, the quantity $\Delta=D(S,ke)$ increases in
both $a$ and $e$ whenever $ke\le S/2$. If $e\ge1/4$, then $a\ge1/3$ since $r(1/3)=1/4$.
Thus $\Delta\ge\Delta(1/3,1/4)=2676/1885>\sqrt2$.

It remains to prove $(1-e)\Delta>1$ for $e\le1/4$. If $a\le1/4$,
then $(1-e)\Delta\ge(1-ka)(2-\varphi(S))$, whose excess over one is
\[
 \frac{2a(1-2a-5a^2+4a^3)}{(1-a^2)(1+2a-a^2)}>0.
\]
For $a\ge1/4$ use $(1-e)\Delta(1/4,e)$ as a lower bound. With $a$
fixed at $1/4$, the formula for $\Delta$ is defined for $0\le e\le1/4$.
Writing $F(e)=\Delta(1/4,e)$, we have $F'\ge0$ and $F''\le0$ by
convexity of $\varphi$. Thus the second derivative of $(1-e)F(e)$
is $(1-e)F''(e)-2F'(e)\le0$, so its minimum occurs at an endpoint.
At $e=0,1/4$ its values are $2-\varphi(17/20)>1$ and $633/616>1$.
The triangle-area bound finishes the proof.
\end{proof}

\begin{lemma}\label{lem:two-side-bridge}
Suppose $D$ contains $v_{10},v_{11}$ and $T$ contains $v_{12}$.
On each vertical side let two further squares contain respectively
a boundary pair and the remaining corner, with every top-corner
singleton excluding $v_{12}$ and every bottom-corner singleton excluding
$v_{10}$. These six oblique unit squares cannot cover $\mathcal Q$.
\end{lemma}
\begin{proof}
Each of the three vertical pairs meets two horizontal rows, where
its chords have total length less than one by \cref{lem:parallel}.
The same bound holds for a corner singleton meeting two rows. If it
meets only its corner row, it misses the midpoint of that row and
covers less than one there. The rows have total length six, so $T$
must cover more than one. It cannot meet the bottom by diameter, and
if it met the middle row, \cref{lem:parallel} would limit its total
to less than one. Thus $T$ contributes only on the top row.

Apply \cref{eq:pair-parameters} with $O=v_{10}$, $P=v_{11}$
and positive transverse direction to the left. Put $a=\beta$ and
$b=\alpha$. Then the
left and right middle arms of $D$ are $u=\beta-z\in[0,a]$ and
$v=\alpha-h\in[0,b]$, where $b=g(a)$. Its bottom arms are $b-v,a-u$, and its upward
extension is $e=\min(k(a)u,v/k(a))$. Write $(x,y)$ for the middle
and bottom arms on one side, so $x+y<1$. Put $m=\min(a,b)$.
Since $g$ interchanges $a,b$ and fixes $\rho$, we have $m\le\rho$,
$\max(a,b)=g(m)$ and $k(m)=\min(k(a),1/k(a))$. In particular
$e\le k(m)m$ by the formula for $e$ and the bounds on $u,v$.
We show that the corner squares on that side contribute a top interval
of length at most $\varphi(x+y)$, and miss the central line just above
$(1,1+e)$.

\emph{Lower pair.} Its bottom arm is at least $1-y$. Its middle arm
$d\le\varphi(y)$ leaves a gap $[d,1-x]$ which only the top corner can
bridge. Indeed the opposite-side squares miss this half by diameter
or \cref{lem:parallel}. In coordinates down and inward from the top corner, the bridging
square contains $(0,0),(1,d),(1,1-x)$. By \cref{lem:corner-bridge}
its top reach is at most $d+\varphi(x)\le\varphi(y)+\varphi(x)
\le\varphi(x+y)$, and it meets the central line only at heights at
least $2-\varphi(x)$.
Since $x\le g(m)$ and $e\le k(m)m\le m$,
we have $1-\varphi(x)\ge4m/(1+3m)>e$. The boundary pair misses the central
line by \cref{lem:parallel}.

\emph{Upper pair.} The bottom corner must have bottom reach at least
$1-y$, so its middle chord has length at most $y$. The pair therefore
has middle arm at least $1-x-y$, and top arm at most
$g(1-x-y)=\varphi(x+y)$. The pair misses the central line. Every
central point above height one is too far from the bottom corner.

Now put $k=k(m)$ and $S=a+b$. The two arm sums on the right and left
are $X=a+v-u$ and $S-X=b+u-v$. Both are at least $ke$, since
$u\ge e/k(a)$ and $v\ge k(a)e$. Convexity of
$\varphi(X)+\varphi(S-X)$ bounds this sum by
$\varphi(ke)+\varphi(S-ke)$. Thus $T$ covers a top interval of
length at least $\Delta(m,e)$ and, by closedness, the point $(1,1+e)$
immediately below the open central gap. This contradicts
\cref{lem:interval-triangle}.
\end{proof}

\input{figures/two-side-bridge.tex}

By \cref{prop:center-priority}, the remaining two-pair patterns
$5,6,7$ satisfy \cref{lem:two-side-bridge}.

\subsection{Patterns 8 and 9: one square without an assigned vertex}
In patterns 8 and 9, let $A,G,D$ contain the left, top and central
pairs in \cref{fig:incidence-patterns}, $R$ the right pair and $Q$
the remaining corner. Only $D$ contains $v_{10}$, and the unused
square $Z$ excludes $v_{11}$. In pattern~9 assume $v_{21}\notin Q$,
since otherwise exchanging $Q,R$ gives pattern~8.

Consider the bottom-left and middle-left horizontal unit segments.
The top pair and the right pair miss their interiors by \cref{lem:parallel} or
diameter. The right corner misses their interiors by diameter and,
for the bottom corner, by exclusion of $v_{10}$. The two chords of
$A$ and of $D$ each total less than one, so $Z$ covers positive length
there. In particular $Z$ cannot contain the right singleton corner
or a top pair. If $Z$ contains an endpoint of $A$ or $R$, split
that pair between its square and $Z$. Splitting $A$ gives pattern~4
or~2, respectively, and splitting $R$ gives pattern~0. The weighted
bounds exclude all three.

In pattern~8, if $Q$ contained $v_{12}$, both $G,Q$ would miss the
bottom and middle rows. There $A,D,R$ each cover less than one, and
$Z$ at most one by \cref{lem:parallel} or exclusion of both midpoints.
This gives a total strictly less than the required four.
In pattern~9, $Q$ contains $v_{20}$, so distance alone excludes
$v_{12}$ from $Q$. In either pattern, if $v_{02}\in Z$, assign
$v_{02}$ to $Z$ and $v_{12}$ alone to $G$. The square $Z$ cannot
also contain $v_{12}$, since it cannot contain a top pair. Together
with the uniqueness of the square at $v_{10}$, these exclusions give
the hypotheses of \cref{lem:two-side-bridge}, a contradiction.
The only grid vertex still possible in $Z$ is $v_{12}$.

We use two choices of grid edges. Each forces $Z$ to contribute
more than one unit of length, but in different parts of the grid.
Let $\mu$ count length on the bottom and middle rows and on the
top-right and left-upper segments. Let $\nu$ count length on the
bottom row, the middle-right and top-right segments, and all three
upper vertical segments. The assigned squares satisfy
\[
\begin{array}{c|c|ccccc}
 &\text{mass}&A&G&D&R&Q\\\hline
\mu&6&{<}1&{<}1&{<}1&{<}1&{\le}1\\
\nu\ (8)&7&{<}1&{<}1&{<}1&{<}1&{\le}2\\
\nu\ (9)&7&{<}1&{<}1&{<}1&{<}2&{\le}1
\end{array}
\]
For example, under $\mu$ the square $A$ contributes its two inward
arms and its upward extension. Their sum is less than one by
\cref{eq:pair-K}. Square $G$ contributes its left arm and its
extension to the right, which satisfy the same bound.
For the other paired squares use \cref{lem:parallel,lem:pair}, including
the complete bottom chord bound for $D$ under $\nu$. In pattern~9,
$\nu$ also counts $R$'s unit pair. For $Q$, each direction counts
at most one, by the two-chord bound or a single unit segment.
Under $\mu$ it contributes only horizontally, as it also does under
$\nu$ in pattern~9 by exclusion of $v_{21}$. Coverage now requires
both $\mu(Z)>1$ and $\nu(Z)>1$.

Suppose $v_{12}\in Z$. Its positive contribution on the left
must be on the middle row, strictly left of the excluded center.
Use coordinates left and down from $v_{12}$ and projection intervals
$[U-1,U],[V-1,V]$, where $U,V\in[0,1]$. A middle-left
point $(x,1)$ gives $U>s$, so exclusion of $(0,1)$ forces $V<c$.
The middle-left, top-right and left-upper lengths are bounded by
\[
 \frac{U-s}{c}-\frac{c-V}{s},\qquad
 \frac{1-U}{c},\qquad \frac{1-c}{s},
\]
respectively. Indeed, on the middle row the first projection gives
$x\le(U-s)/c$ and the second gives $x\ge(c-V)/s$. On the top row
the first projection gives $x\ge(U-1)/c$, and on the left side
$c+sy\le U\le1$. Adding the three bounds and using $V<c$ gives
$\mu(Z)<(1-s)/c+(1-c)/s=\alpha+\beta<1$, a contradiction. Hence
$Z$ contains no grid vertex.

To finish, we first locate $Z$ using $\mu$, then bound $\nu(Z)$.
Since $\mu(Z)>1$, $Z$ meets the left-upper segment in positive length. Two adjacent horizontal chords total less than one, and a single
horizontal interval avoiding all vertices lies in one unit segment.
A unit square containing $(0,y),(x,-1)$ with $x,y>0$ must contain
the origin. Indeed the second projection of the origin lies between
theirs, so its exclusion would force $cx>s$ in the first projection.
But then $sx+c+cy>c+s^2/c=1/c>1$, contradicting the bound on the
second projection.
Applied at $v_{01},v_{11},v_{12}$ after interchanging or reflecting
axes, this excludes contact of $Z$ with the bottom, middle-right and
top-right segments, respectively. The right boundary is too far away.
Only the left-upper and central-upper segments remain for $\nu(Z)$.
Their chords total less than one if both are met, and one alone has
length less than one since its endpoints are excluded. This contradicts
$\nu(Z)>1$ and finishes case~\textup{(II)}. Only patterns~1 and~3
of case~\textup{(I)} remain.

%% file: figures/two-side-bridge.tex
\begin{figure}[htbp]
\centering
\begin{tikzpicture}[x=3.1cm,y=3.1cm,font=\small,>=stealth,
    sq/.style={fill=black!6,fill opacity=0.75,draw=black!65,line width=0.55pt},
    sqD/.style={fill=black!11,fill opacity=0.75,draw=black!85,line width=0.7pt},
    forced/.style={line width=1.6pt,line cap=round},
    dim/.style={thin,black!70}]
  \filldraw[sq] (-0.2299,0.0560) -- (0.0067,1.0276) -- (0.9783,0.7910) -- (0.7417,-0.1806) -- cycle;
  \filldraw[sq] (0.8309,0.8831) -- (0.9920,1.8701) -- (0.0051,2.0312) -- (-0.1560,1.0442) -- cycle;
  \filldraw[sq] (2.3710,1.1648) -- (1.4571,0.7588) -- (1.0512,1.6727) -- (1.9650,2.0787) -- cycle;
  \filldraw[sq] (1.1762,1.0330) -- (0.9920,0.0501) -- (1.9749,-0.1341) -- (2.1591,0.8487) -- cycle;
  \filldraw[sqD] (1.7207,0.4699) -- (1.0066,1.1700) -- (0.3065,0.4559) -- (1.0206,-0.2442) -- cycle;

  \foreach \k in {0,1,2} {
    \draw[gray!60,thin] (\k,0) -- (\k,2) (0,\k) -- (2,\k);
  }

  \draw[forced,densely dashed] (1,1.16327) -- (1,1.46);
  \draw[forced] (0.19623,2) -- (1.78787,2);
  \filldraw[fill=white,draw=black,line width=0.85pt] (0.19623,2) circle (1.7pt);
  \filldraw[fill=white,draw=black,line width=0.85pt] (1.78787,2) circle (1.7pt);
  \filldraw[fill=white,draw=black,line width=0.85pt] (1,1.16327) circle (1.9pt);

  \draw[gray!65,line width=1.2pt] (0.12,1) -- (0.84,1);

  \filldraw[fill=white,draw=black,line width=0.7pt] (0.1200,1) circle (1.4pt);
  \filldraw[fill=white,draw=black,line width=0.7pt] (0.8400,1) circle (1.4pt);
  \filldraw[fill=white,draw=black,line width=0.7pt] (1.1800,1) circle (1.4pt);
  \filldraw[fill=white,draw=black,line width=0.7pt] (1.3500,1) circle (1.4pt);

  \foreach \x in {0,1,2} {
    \foreach \y in {0,1,2} {\fill (\x,\y) circle (1.6pt);}
  }

  \draw[dim] (0.19623,2.05) -- (0.19623,2.14) (1.78787,2.05) -- (1.78787,2.14);
  \draw[dim,<->] (0.19623,2.10) -- node[above=1pt] {length $\ge \Delta(m,e)$} (1.78787,2.10);

  \draw[dim,dotted] (1,1.16327) -- (1.23,1.16327);
  \draw[dim,<->] (1.19,1.16327) -- node[right=1pt] {$1-e$} (1.19,2);

  \node at (1.0,0.48) {$D$};

  \node[below left=1pt] at (1,2) {$v_{12}$};
  \draw[dim] (0.77,1.32) -- (0.97,1.19);
  \node[left=0pt] at (0.77,1.32) {$(1,1+e)$};
  \node[below=1pt] at (0.92,1) {$u$};
  \node[below=1pt] at (1.09,1) {$v$};
  \node[above=2pt] at (0.87,0) {$b-v$};
  \node[above=2pt] at (1.13,0) {$a-u$};
  \node[below=2pt] at (0.06,1) {$d$};
  \node[above=1pt] at (0.46,1) {bridge};
  \node[left=2pt] at (-0.12,0.52) {lower pair};
  \node[left=2pt] at (-0.08,1.58) {top corner};
  \node[right=2pt] at (2.18,1.58) {upper pair};
  \node[right=2pt] at (2.10,0.40) {bottom corner};
\end{tikzpicture}
\caption{The two side configurations in \cref{lem:two-side-bridge}.
The top corner square on the left bridges the middle-row gap. The
dashed central gap forces $T$ to contain $(1,1+e)$ and the marked
top interval at perpendicular distance $1-e$.}
\label{fig:two-side-bridge}
\end{figure}
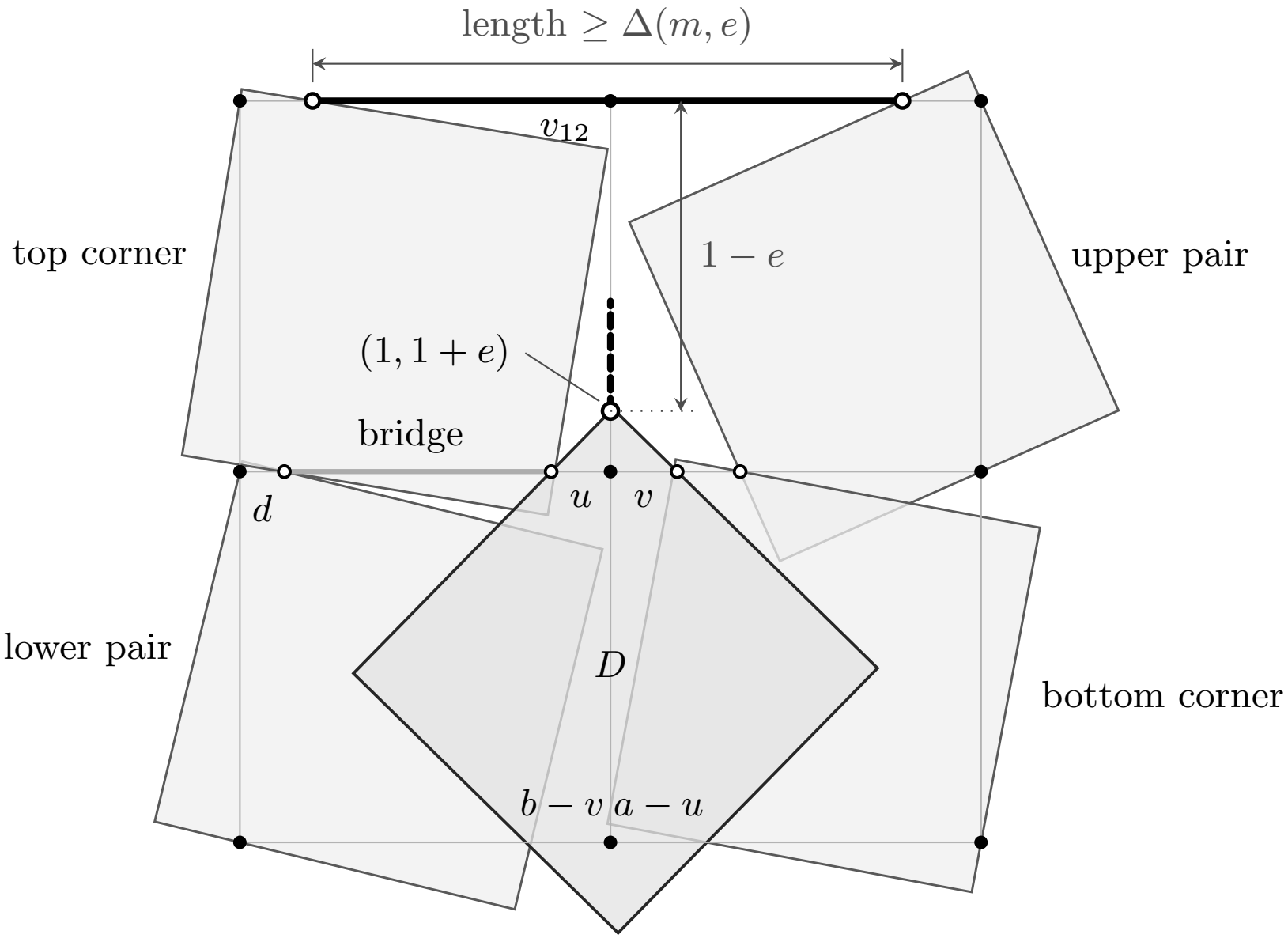

%% file: sections/pattern1-simple.tex
\section{Pattern 1}\label{sec:pattern1}
Use the labels in \cref{fig:incidence-patterns}. The three pairs lie
on the left, top and bottom sides. The following table records the
inward arms at the two endpoints, in the order displayed, and the
extension beyond the midpoint.
\[
\begin{array}{c|c|c|c|c}
 \text{square}&\text{pair}&\text{first arm}&\text{second arm}&\text{extension}\\\hline
 A&v_{00},v_{01}&a_B\ (\text{bottom})&a_M\ (\text{middle})&e_A\ (\text{up})\\
 B&v_{02},v_{12}&b_L\ (\text{left})&b_C\ (\text{central})&e_B\ (\text{right})\\
 C&v_{20},v_{10}&c_R\ (\text{right})&c_C\ (\text{central})&e_C\ (\text{left})
\end{array}
\]
Thus $a_B+a_M+Ke_A<1$ by \cref{lem:pair}, with analogous bounds for
$B,C$. The remaining squares $D,E,J$ are assigned $v_{11},v_{21},v_{22}$,
respectively. Neither $J$ nor $E$ contains both $v_{21}$ and $v_{22}$,
since assigning them as a pair would give pattern~10.
Call the left, bottom and top sides \emph{full} when covered by $A,B$,
$A,C$ and $B,J$, respectively. For example, the left side is full precisely when $e_A+b_L\ge1$.
Any gap left by the two specified squares must be filled by the other
four. We first decide which gaps are possible.

Throughout this pattern put $m=a_M$, $e=e_A$, $z=e_C$, $x=c_C$,
$y=b_C$ and $w=e_B$. Let $H$ be the length of the intersection of $E$ with the right
side, and let $u,d$ be the upward and rightward reaches of $D$ from
the center, restricted to $\mathcal Q$.

\paragraph{Two bounds on the right side.}
Suppose there is a top gap and $D$ misses it. Only $E$ can fill
the gap, so by closedness it contains $(1+w,2)$, and it also contains $(2,1)$. Its right chord has both
endpoints at or below height two. The lower endpoint is at least
$H$ below the top, so the diameter bound gives
$(1-w)^2+H^2\le2$ and $H\le1+w$.

Now suppose $B$ and $D$ leave a gap above the center on $x=1$
and $J$ covers it. The endpoints and the top-right corner give
$(0,0),(1,y),(1,1-u)$ in $J$, using coordinates measured leftward and downward from $(2,2)$. By \cref{lem:corner-bridge},
$J$'s right arm is at most $y+\varphi(u)$. If $D$ misses the right
side, coverage gives $H\ge2-c_R-y-\varphi(u)$. If the top is also
full, the top chord of $J$ has length at least $1-w$, so its middle
chord has length at most $w$. On the middle-right edge, $D$ can cover at most $d$ and $J$
at most $w$. Thus $E$ must cover at least $1-d-w$ on the middle-right segment, giving
\begin{equation}\label{eq:p1-bridge-area}
 H(1-d-w)\le1.
\end{equation}
Indeed, if $1-d-w>0$, some point of $E$ lies at least this far
from the right side. Apply \cref{eq:triangle} with the right chord
as base. If $1-d-w\le0$, the inequality holds automatically.

\subsection{Boundary gaps and the central line}
A left gap lies above $v_{01}$. The squares $C,E,J$ are too far
away, so only $D$ can fill it. A bottom gap lies to the left of
$v_{10}$, out of reach of $B,E,J$, so again $D$ must fill it. By \cref{lem:side-gap} a left gap forces $D$ to miss
the bottom, right and top-right segments. Rotating this statement by $(x,y)\mapsto(2-y,x)$ shows that
a bottom gap forces $D$ to miss the right side, the top side and the
upper half of the left side. Thus either
gap forces the other side to be full.

\begin{lemma}\label{lem:p1-bottom-capacity}
If an oblique unit square contains $(0,0)$, meets $\{(x,1):0<x<1\}$
and excludes $(0,1)$, its total intersection length with
$[0,1]\times\{0,1\}$ and $\{0\}\times[-1,1]$ is less than two.
\end{lemma}
\begin{proof}
Under $(X,Y)=(1-y,x)$ the square contains $(1,0)$, meets the
positive vertical axis and excludes the origin. The required length
is at most $h_L+h_R+u+\ell<2$ by \cref{p3:gap-capacity}.
\end{proof}

\begin{lemma}\label{lem:p1-gap-central-line}
In pattern~1, a left or bottom gap forces $E$ to miss $x=1$.
\end{lemma}
\begin{proof}
Suppose $E$ meets $x=1$. Measure the bottom-left and middle-left unit
segments and the central and right vertical sides of the grid. In the left-gap
case also measure the left side. The table gives upper bounds on the lengths covered by the indicated
squares. In the last column we count the union so as to count any
overlap only once. The bounds for $A,C,J$ are strict.
\[
\begin{array}{c|c|ccccc}
 &\text{required}&A&B&C&J&D\cup E\\\hline
 \text{left gap}&8&2&1&1&1&3\\
 \text{bottom gap}&6&1-Ke_A&b_C&1&1&3
\end{array}
\]
For instance, the two horizontal segments receive lengths $a_B,m$
from $A$. In the first row we also count $1+e$ on the left side.
Since $a_B+m+Ke<1$, this gives both entries for $A$. The contribution
from $C$ is at most $c_C+c_R+z<1$.
For $B,J$ use the parallel-chord bound, or the right arm of $J$
when it misses $x=1$. A left gap gives $D,E$ less than one each on
their two vertical lines. They cover at most one middle-left segment
between them and miss the bottom-left segment.

For a bottom gap the left side is full, so $e_A>b_C+Ke_B$.
Square $D$ misses the top and right sides and excludes $(1,0)$, since
otherwise its central pair and the pairs of $A,B$ give pattern~0.
Hence \cref{lem:p1-bottom-capacity} in left/down coordinates at the
center bounds its contribution by two. If $E$ misses the center, it
misses the middle-left segment and its vertical chords total less than
one. Otherwise both squares contain the center. On each of the three
rays from it (up, down and left), their covered intervals are nested.
Count the whole union on that ray for the square reaching farther,
breaking ties arbitrarily. If $D$ receives a ray, $E$ contributes less than
one by the parallel-chord bound when this ray is left, or by the
complete-chord pair bound when it is vertical. If $E$ receives all
three, $D$ retains at most the bottom-left segment, and $E$ has vertical
chords totaling less than one and leftward extension at most $\rho$.
In this last case the union contributes at most $1+1+\rho<3$.
This proves the last column. The first row sums to eight before
the strict bounds are applied. The second sums to $6-Ke_A+b_C<6$.
Both contradict coverage. Outside $\mathcal Q$, the line $x=1$ is beyond $E$'s diameter
from $(2,1)$.
\end{proof}

\subsection{Excluding a left gap}\label{sec:p1-left-gap}
Assume that the left side has a gap. We show first that the top
must be full. The full bottom gives $a_B+z\ge1$, hence $z>m+Ke$.
Since $D$ covers the left gap of length $1-e-b_L$, its central chord
is shorter than $e+b_L$. By \cref{lem:p1-gap-central-line}, $J$ covers
central length $j>2-y-x-e-b_L>1-x-e+Kw>0$ and right length less
than $1-j$. Hence $H>1+Kz-e+Kw>1+w$. Since $D$ misses any top gap,
the top is full.

Let $h=1-b_L$. Relative to $(0,1)$, $D$ contains $(0,e),(0,h),(1,0)$.
For its orientation parameter $a=(1-c)/s$, put $b=g(a)$ and $\xi=b-h$.
Compare an upward point $(1,u)$ with $(0,e)$ along $(c,s)$, and
a downward point $(1,-v)$ with $(0,h)$ along $(-s,c)$. We obtain
$c+s(u-e)\le1$ and $s+c(v+h)\le1$, hence $u\le a+e$ and
$v\le\xi$. Comparing $(1+d,0)$ with the same two points gives
$c(1+d)-se\le1$ and $s(1+d)+ch\le1$. Thus the rightward reach is at most
$\min\{k(a)(a+e),\xi/k(a)\}$. Only $C,D$ cover the lower
central segment, so the downward reach of $D$ is at least $1-x>0$. Thus $0<h<b$
and $x\ge1-\xi$.
Since $a_B\ge1-z$ and $b_L=1-h$ are long arms of $A,B$, respectively,
the pair estimates give, with $f(0)=+\infty$,
\[
 e\le\min\{h,\tau(z)\},\quad z\le\min\{\rho,f(1-\xi)\},\quad
 y\le\varphi(h),\quad w\le\min\{\tau(h),(h-y)/K,f(y)\}.
\]
In particular $e\le\tau(\rho)=(2-\sqrt2)/4<3/20$.
Together $B,C,D$ cover central length less than
$y+x+e+b_L<1+x+e-Kw<2$, so $J$ bridges the upper gap.
Now $a+e\le a+g(a)\le1$ and $c_R\le g(x)\le\varphi(\xi)$.
The bridge bounds therefore give $H\ge2-y-\varphi(\xi)-\varphi(a+e)$
and $H(1-d-w)\le1$.

\input{figures/pattern1-left-gap.tex}

\paragraph{Reducing the number of variables.}
The inequalities for $z$ and $e$ give $e\le\tau(\min\{\rho,\tau(\xi)\})$. We use the simpler bound
\begin{equation}\label{eq:p1-left-extension}
 12e\le\xi\quad\text{or}\quad 24e\le36\xi-17 .
\end{equation}
Indeed, $\tau\circ\tau$ is convex on $[0,7/12]$ and takes the values
$0$, $1/24$ and $2401/17040<1/6$ at $0,1/2,7/12$, respectively.
The two lines in \cref{eq:p1-left-extension} bound its successive
secants from above. For $\xi\ge7/12$ the second line is at least $1/6>3/20$.
Also $w\le f(y)\le(1-y)/2$ when $y\ge1/2$.
Let $\bar e$ be the minimum of $h,3/20$ and the larger of the two
bounds in \cref{eq:p1-left-extension}. Replace $e$ by $\bar e$ in
the bounds for $d$ and $H$ and put $S=\varphi(\xi)+\varphi(a+\bar e)$.
Then $2-S-y\le H\le10/7$, so $S+y\ge4/7$. Moreover
$d+w\ge(H-1)/H\ge7(1-S-y)/10$. In particular, with
$d_{\max}=\min\{k(a)(a+\bar e),\xi/k(a)\}$, every cover gives a
solution in the four real variables $a,\xi,y,w$ to
\[
\begin{gathered}
 0<a<1,\quad \xi>0,\quad h=g(a)-\xi>0,\quad
 0\le y\le\varphi(h),\quad 0\le Kw\le h-y,\\
 S+y\ge4/7,\qquad d_{\max}+w\ge7(1-S-y)/10,\qquad
 y\ge1/2\ \Longrightarrow\ 2w\le1-y .
\end{gathered}
\]
Here $h,\bar e,d_{\max},S$ are expressions in $a,\xi$.
This is the first computational test, \texttt{left-gap.smt2}.
Z3 returns \texttt{unsat}, meaning that no choice of the four real
variables satisfies these conditions. This excludes a left gap.

\subsection{Excluding a bottom gap}
Now suppose the bottom has a gap. By \cref{lem:p1-gap-central-line},
only $A,D$ cover the middle-left segment. The parallel bottom and
middle chords of $D$ give $z>1-a_B-m>Ke$.
The full left side gives $e>y+Kw$. If the top had a gap, $E$
would contain both $(2,c_R)$ and $(1+w,2)$, since $D$ misses the
right and top. By diameter $w>1-c_R>x+Kz$, contradicting
$w>Kz>K^2e>K^3w$. Hence the top is full.

Put $p=1-m$, $q=1-a_B$ and $S=p+q-1>Ke$.
The bottom-left gap and middle-left segment give $D$ lengths $q-z$ and
$p$. By \cref{lem:p1-bottom-capacity} its central chord has length
less than $1-S+z$. The central contributions of $B,C,D$ therefore total
less than $y+x+1-S+z<2$, so $J$ bridges the upper gap.

In left/down coordinates at the center $D$ contains
$(q,1),(z,1),(p,0),(0,0)$. Set $a=(1-c)/s$ for $D$ in these coordinates.
The arms $1-q$ and $1-p$ of $A$ satisfy $1-p\le\varphi(q)$.
In $D$, projecting $(p,0)$ and $(z,1)$ gives $s(p-z)+c\le1$.
Projecting $(0,-u)$ against $(q,1)$ and $(z,1)$ gives
$cq+s(1+u)\le1$ and $c(1+u)-sz\le1$. Together these bounds give
\[
 G(q):=1-q/(2-q)\le p\le a+z,\qquad
 u\le\min\{(g(a)-q)/k(a),\ k(a)(a+z)\}.
\]
In particular $q\le g(a)$. Suppose $u\ge z$.
Then $q\le g(a)-k(a)z$ and
$a+z\ge G(q)\ge1-(g(a)-k(a)z)/(2-g(a))$. Clearing denominators gives
$z(1-3a^2)\ge3a(1-a)^2$. Since
$3(1-a)^2-2(1-3a^2)=(1-3a)^2$, this implies $z\ge2a$.
Thus $a\le\rho/2<5/24$, so $k(a)<1/2$ and $u\le k(a)(a+z)<z$,
a contradiction.

The two horizontal chords of $D$ have combined length at least
$(q-z)+(p+d)$, so $d<z-S$, and $S>Ky+K^2w$.
Thus $y<z/K$ and $E$ has middle reach greater than $1-z+Ky$.
The right chord of $E$ exceeds $1+\alpha z-y$, where
$\alpha=1+\sqrt2-1/(2-z)$, by $c_R+(1+\sqrt2)z\le1$ and $u<z$.
On $[0,z/K]$ the first factor $1-z+Ky$ is at most one and the second
$1+\alpha z-y$ is greater than one, since $\alpha>1/K$. Their product therefore
increases with $y$. Even at zero it exceeds one, since
$1/(1-z)+1/(2-z)\le312/133<1+\sqrt2$ for $z\le5/12$.
This contradicts \cref{eq:p1-bridge-area}.

\subsection{Normalization and three full sides}
\begin{lemma}\label{lem:normalization}
Let an oblique unit square contain $(0,0),(1,0)$. It has a translate
whose positive-quadrant intersection contains the original one and whose
projection strips are
\[
 0\le cX+sY\le1,\qquad -J_0\le-sX+cY\le1-J_0,
 \qquad s\le J_0\le\min(1,s/c).
\]
For $a=(1-c)/s$ and $e=J_0/s-1$, the vertical arms at $(1,0),(0,0)$
are $a,g(a)-k(a)e$, and the forward extension is
$e\in[0,\min(r(a),f(a))]$.
\end{lemma}
\begin{proof}
Translate in the direction of the first normal until its projection
interval is $[0,1]$. This does not change the projection onto the
second normal. The original interval contained zero, so its upper
endpoint was at most one. Every point in the closed first quadrant
has $cX+sY\ge0$, and hence no such point of the square is lost. The second interval $[-J_0,1-J_0]$
has $s\le J_0\le1$. We can lower $J_0$ to $s/c$ if necessary, since
$-sX+cY\ge-s/c+Y/c\ge-s/c$ throughout the quadrant part of the first
strip. At $X=1$ the first strip gives the upper endpoint
$Y=(1-c)/s=a$. At $X=0$ the second gives $Y=(1-J_0)/c=g(a)-k(a)e$.
On $Y=0$ the right endpoint is $\min(1/c,J_0/s)=J_0/s$.
Since $J_0\le\min(1,s/c)$, subtracting one gives the two bounds
$1/c-1=r(a)$ and $1/s-1=f(a)$ for $e$.
\end{proof}

We have excluded left and bottom gaps. Apply \cref{lem:normalization}
at the target corners of $A,B,C$, with the first local axis pointing
along each assigned pair. The target lies in the corresponding closed
quadrant, so these translations preserve the cover. Use the same
letters for the new lengths. The full left and bottom
sides are preserved, and pattern~10 still excludes $(2,1)\in J$.
Full sides and pair bounds give $z>m+Ke$, $e>y+Kw$, and
$m\le\varphi(\rho)<5/19$, so $m/(1-m)\le Km$.
Only $D$ covers points just beyond $(m,1)$ on the middle-left segment.
If $E$ misses the center, convexity excludes it there. If it contains the
center, its pair extends left by at most $\rho<1-m$.
Thus $L=(m,1)\in D$, whence $D$ misses the right side by diameter
and has central chord at most $1/(1-m)$ by area.
If $E$ met $x=1$, its chords on the central column and the right
side would total less than one. The same bound holds for $J$,
either by \cref{lem:parallel} or because it misses $(2,1)$.
Adding the contributions of $A,B,C,D,E,J$ on the two lines gives
less than
\[
 0+y+(1-Kz)+\frac{1}{1-m}+1+1
 =4+y+\frac m{1-m}-Kz<4.
\]
The last inequality follows from $m/(1-m)\le Km$, $z>m+Ke$
and $e>y$. The two lines require length four, a contradiction.
Hence $E$ lies in $x>1$, so $X=(1,x)\in D$ by lower central coverage.
Its triangle with $L$ bounds $D$'s upward reach by
$u\le x+m/(1-m)$, whence $u+y<x+Kz<1$.
Thus $J$ bridges the upper gap. It must spend at least
$2-y-x-1/(1-m)$ of its length on the central column. Since its two
vertical chords total less than one, the right side requires
\[
 H\ge 2-c_R-\bigl(1-(2-y-x-1/(1-m))\bigr)
 >1+Kz-y-\frac m{1-m}>1+w.
\]
Here $x+c_R+Kz<1$, and $Kz-m/(1-m)>K^2e>y+w$.
Since $m\le\varphi(z)$ and $x+\sqrt2z\le1$, the triangle
obstruction \cref{eq:early-triangle-excess} applied to $L,X$ excludes
every top-gap point from $D$. But $H>1+w$, so the top side is full.

\subsection{A point forced by interior coverage}\label{sec:p1-interior}
Let $z_0=2m/(1+m)+k(m)e=1-a_B$.
Full sides give $z_0\le z\le\min(r(x),f(x))$, $e\le r(m)$,
$y\le\varphi(e)$ and $w\le\tau(e)$. To see that $m<x<1-m$, observe that $x\le m$ gives
$r(x)\le r(m)<2m/(1+m)$ since $m<1/3$, and $x\ge1-m$ gives
$f(x)\le m^2/(2(1-m))<2m/(1+m)$.

In global coordinates $(X,Y)$, the relevant supporting lines of
$A$ and $C$ in the lower-left cell give the respective constraints
$X\le1-z_0+k(m)Y$ and $X\ge1-r(x)+k(x)Y$. They intersect at
\[
 p_y=\frac{r(x)-z_0}{k(x)-k(m)},\qquad p_x=1-z_0+k(m)p_y .
\]
We have $0\le p_y<x$ and $m<p_x<1$, since
$r(x)\ge z_0=k(m)(1-m+e)>k(m)x$ and $p_x\ge1-z_0\ge1-\rho$.
Since $k(x)>k(m)$, increasing $Y$ slightly above $p_y$ makes the
lower bound for $C$ strictly larger than the upper bound for $A$.
Points between the lines approach $P=(p_x,p_y)$ from above.
They lie in the open lower-left cell, which $B$ cannot enter since
its top pair prevents it from meeting the middle row. They are more
than $\sqrt2$ from $(2,2)$, so $J$ misses them. Since $E$ lies in
$x>1$, only $D$ remains. Closedness now gives $P\in D$.
Put $h=1-p_x$, $v=1-p_y$. In left/down coordinates from the center,
the points $L,P,X$ and the endpoints of the two reaches give five
points of $D$ in addition to the origin:
\begin{equation}\label{eq:p1-five}
 (1-m,0),\quad(h,v),\quad(0,1-x),\quad(0,-u),\quad(-d,0).
\end{equation}
The two supporting lines give $h=k(x)(x-p_y)=k(m)(v-m+e)$.
In $D$ the vertical segment of length $1-x+u$ has a point at
distance $1-m$ from its line. The horizontal segment of length
$1-m+d$ has a point at distance $v=1-p_y$. Applying \cref{eq:triangle}
twice gives
\[
 (1-x+u)(1-m)\le1,\quad (1-m+d)(1-p_y)\le1,
 \qquad
 u\le x+\frac m{1-m},\quad d\le m+\frac{p_y}{1-p_y}.
\]

Put $C_*=g(x)-k(x)z_0$, $Y_*=\varphi(e)$ and $W_*=\tau(e)$.
The upper bridge and \cref{eq:p1-bridge-area} yield $u<1$,
$1\le H\le\sqrt2$, $H\ge2-C_*-Y_*-\varphi(u)$ and $H(1-d-W_*)\le1$.

\paragraph{The two ends of the range of $x$.}
For small $x$ the lower bound on $H$ grows faster than the possible
loss in $1-d-W_*$. In fact, for $0<x\le1/100$, $m\le z_0\le r(x)\le3x^2$ and
$Y_*,W_*\le e\le r(m)\le m$. Thus
$u\le11x/10$ and $d+W_*\le2m+x/(1-x)\le11x/10$.
Using $1-g(x)\ge19x/10$ and $\varphi(u)\le3u/5$ gives
$H\ge1+6x/5$, contradicting $(1+6x/5)(1-11x/10)>1$.

For $\delta=1-x\le1/100$, $z_0\le f(x)$ gives
$m\le\delta^2/(4x-\delta^2)\le\delta/300$.
Again $Y_*,W_*\le m$. Put $W=1-u\ge\delta-m/(1-m)\ge99\delta/100$.
We have $C_*+Y_*\le\delta/(2-\delta)+m<51\delta/100<13W/25$.
As $\varphi(u)=g(W)$, $H\ge1+2W/(1+W)-C_*-Y_*$.
If $W\ge3/10$, then $H>1+6/13-51/10000>\sqrt2$. Thus $W<3/10$ and
$H>1+(20/13-13/25)W>1+W$.
By \cref{lem:three-rays} at $q=1$ with $(L,R,V)=(d,1-m,u)$,
$d+W_*\le5W/7+3m<3W/4<1/4$,
contradicting $(1+W)(1-3W/4)>1$ for $0<W<3/10$.

\input{figures/pattern1-interior.tex}

It remains to treat $1/100\le x\le99/100$.
\subsection{Testing the five points when three sides are full}\label{sec:p1-linear}
The five points in \cref{eq:p1-five} depend on the positions of the
squares. To avoid choosing a particular position, we group the possible
values of $x,m$ into intervals. Within each pair of intervals we move
the five points inward to positions that every feasible square $D$
must still contain. We keep $H$ as a real variable, since the same
right chord constrains both $u$ and $d$.

\paragraph{Bounds for the four points on the axes.}
Divide $[1/100,99/100]$ into 64 equal intervals $[a,b]$ for $x$.
Since $m<x<1-m$, use $[l,n]=[j/64,(j+1)/64]$ for $m$, with
$j=0,\ldots,31$.
Recall that $\psi(t)=2t/(1+t)=\varphi^{-1}(t)$. By \cref{sec:p1-interior},
$\psi(m)\le z_0\le\min\{r(x),f(x),5/12\}$. Since $r$ increases and $f$ decreases, reduce $n$ to
$\min\{n,\varphi(\min(r(b),f(a),5/12))\}$ and discard the pair if $l>n$.
For the right chord we use $1\le H\le\sqrt2<99/70$.
Put
\[
 C=g(a)-k(a)\psi(l)+\varphi(r(n)),\qquad
 u_+=\min\{1,b+n/(1-n)\}.
\]
Then $C_*+\varphi(e)\le C$ and $u\le u_+$.
The inequalities $H\ge2-C_*-\varphi(e)-\varphi(u)$ and
$H(1-d-\tau(e))\le1$ in \cref{sec:p1-interior} give
\[
 H\ge2-C-\varphi(u_+),\qquad
 u\ge u_0=\psi(\max\{0,2-C-H\}),\qquad
 d\ge d_0=\max\{0,1-1/H-\tau(r(n))\}.
\]

\paragraph{The point off the axes.}
The two supporting lines give $v=1-x+h/k(x)$ and
$h=k(m)(v-m+e)$. As $x\le b$, $m\le n$ and $e\ge0$, these imply
$h\ge k(l)(1-b-n+h/k(b))$. Solving for $h$ gives
\[
 h\ge h_0=\max\!\left\{0,\frac{k(l)(1-b-n)}{1-k(l)/k(b)}\right\},
 \qquad v_0=1-b+h_0/k(b).
\]
Here $l\le n<b$. For $b<1/2$ we have
$\varphi(r(b))=b^2/(1-2b^2)<b$, and otherwise $n\le5/19$.
The segment from $(0,1-x)$ to $(h,v)$ reaches height
$1-x+h_0/k(x)\ge v_0$ above $h_0$. As $h_0\le h<1-m$, the point
$(h_0,0)$ belongs to $D$ as well. By convexity $D$ contains
\[
 (1-n,0),\quad (h_0,v_0),\quad(0,1-b),\quad(0,-u_0),\quad(-d_0,0).
\]
\paragraph{Testing one square for all five points.}
Write a first-quadrant normal of $D$ as $p/(1+t^2)$,
$p=(1-t^2,2t)$, $0\le t\le1$. The two dot products with $p,p^\perp$
therefore have ranges of length $1+t^2$ on $D$. Their minima give
the offsets $A,B$ used by \texttt{inside} for all five points.
Explicitly, the same $t,A,B$ must satisfy
\[
 A\le p\cdot X\le A+1+t^2,\qquad
 B\le p^\perp\cdot X\le B+1+t^2
\]
for each of the five points $X$, where $p^\perp=(-2t,1-t^2)$.
The variables $A,B$ here are offsets, not labels for covering squares.

The second test, \texttt{three-full-sides.smt2}, uses six bits to
select one of the 64 intervals for $x$ and five bits to select one of
the 32 intervals for $m$. It asks whether any choice of intervals
admits $H,t,A,B$ satisfying these bounds. Z3 returns \texttt{unsat}.
Every cover with three full sides would give such a choice, so this
excludes the last case of pattern~1.

%% file: figures/pattern1-left-gap.tex
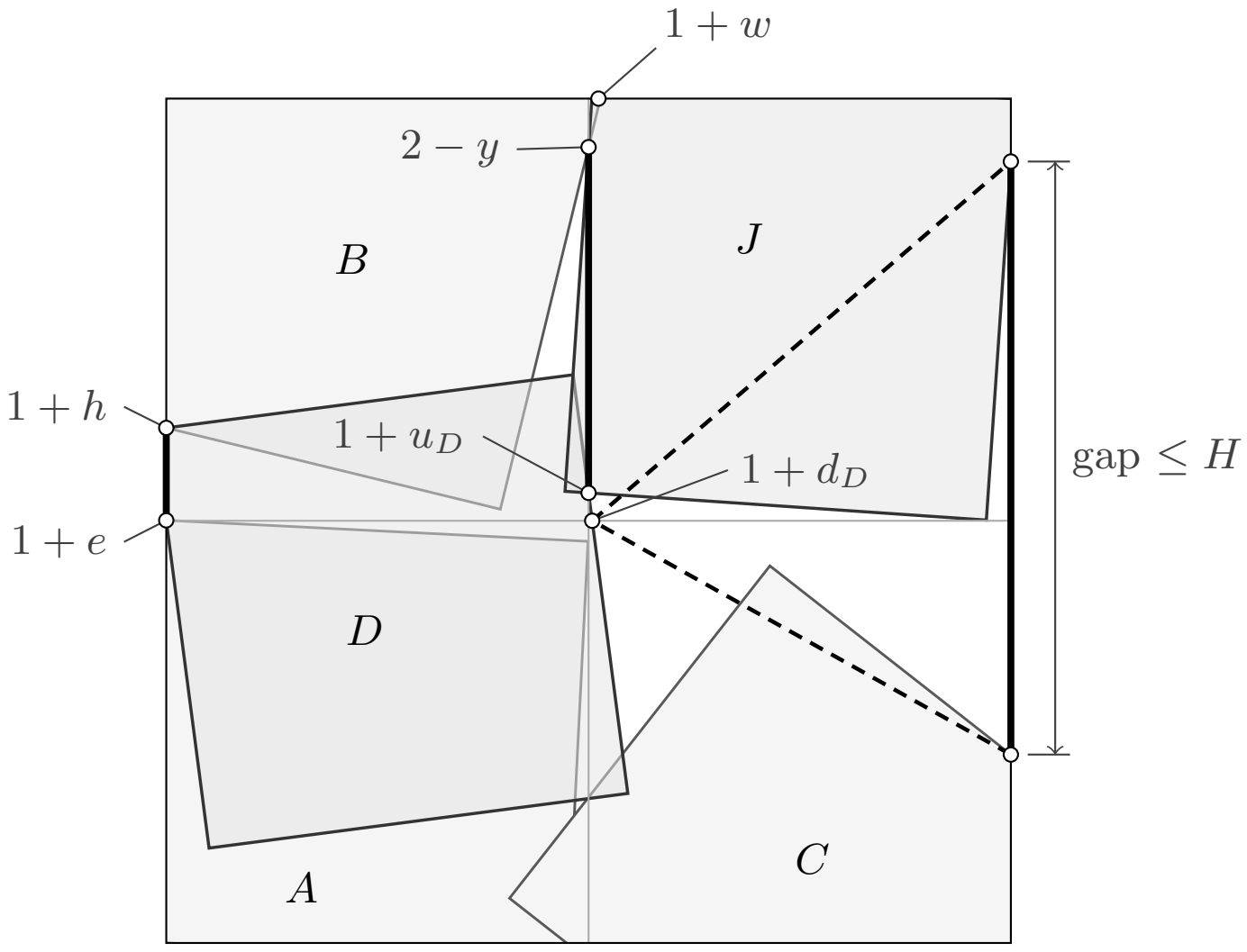
\begin{figure}[htbp]
\centering
\begin{tikzpicture}[x=3.1cm,y=3.1cm,font=\small,
    sq/.style={fill=black!4,draw=black!65,line width=.55pt},
    bridge/.style={fill=black!11,fill opacity=.5,draw=black!80,line width=.65pt},
    chord/.style={line width=1.45pt}, dim/.style={thin,black!75},
    endpoint/.style={circle,draw,fill=white,inner sep=0pt,minimum size=3.0pt}]
  \coordinate (leftlow) at (0,1.001);
  \coordinate (lefthigh) at (0,1.22);
  \coordinate (centrallow) at (1,1.066);
  \coordinate (centralhigh) at (1,1.885);
  \coordinate (apex) at (1.00861640,1);
  \coordinate (rightlow) at (2,.44626124);
  \coordinate (righthigh) at (2,1.85087384);

  \begin{scope}
    \clip (0,0) rectangle (2,2);
    \draw[sq] (-.04995625,.00249937) -- (.00001252,1.00125016) --
       (.99876330,.95128139) -- (.94879453,-.04746939) -- cycle;
    \draw[sq] (.05614047,2.23555021) -- (1.02774931,1.99895715) --
       (.79115625,1.02734832) -- (-.18045259,1.26394138) -- cycle;
    \draw[sq] (1.60002362,-.51067998) -- (.81275345,.10592822) --
       (1.42936166,.89319839) -- (2.21663183,.27659018) -- cycle;
    \draw[bridge] (.10134139,.22474443) -- (1.09292694,.35419749) --
       (.96347388,1.34578304) -- (-.02811167,1.21632998) -- cycle;
    \draw[bridge] (1.01246920,2.06747986) -- (.94429626,1.06980634) --
       (1.94196978,1.00163341) -- (2.01014272,1.99930693) -- cycle;
  \end{scope}
  \draw[gray!65,thin] (1,0) -- (1,2) (0,1) -- (2,1);
  \draw[thin] (0,0) rectangle (2,2);
  \draw[chord] (leftlow) -- (lefthigh) (centrallow) -- (centralhigh)
    (rightlow) -- (righthigh);
  \draw[densely dashed,line width=.85pt] (rightlow) -- (apex) -- (righthigh);

  \node at (.32,.13) {$A$};
  \node at (.44,1.62) {$B$};
  \node at (1.53,.20) {$C$};
  \node at (.47,.74) {$D$};
  \node at (1.38,1.67) {$J$};

  \draw[dim] (leftlow) -- (-.10,.95) node[left] {$1+e$};
  \draw[dim] (lefthigh) -- (-.10,1.27) node[left] {$1+h$};
  \draw[dim] (centrallow) -- (.75,1.20) node[left] {$1+u_D$};
  \draw[dim] (centralhigh) -- (.83,1.88) node[left] {$2-y$};
  \draw[dim] (1.02346667,2) -- (1.16,2.12) node[above right=-2pt] {$1+w$};
  \draw[dim] (apex) -- (1.33,1.12) node[right=-1pt] {$1+d_D$};
  \draw[dim] (2.04,.44626124) -- (2.14,.44626124)
    (2.04,1.85087384) -- (2.14,1.85087384);
  \draw[dim,<->] (2.105,.44626124) -- node[right] {gap $\le H$} (2.105,1.85087384);
  \foreach \point in {leftlow,lefthigh,centrallow,centralhigh,apex,rightlow,righthigh}
    \node[endpoint] at (\point) {};
  \node[endpoint] at (1.02346667,2) {};
\end{tikzpicture}
\caption{Five squares in the pattern~1 left-gap case. The heavy segments
on the left and central lines belong to $D,J$, respectively. The right
gap forces a chord of length $H$ in $E$ and the middle row forces
reach at least $1-d-w$. In this placement $J$ misses the middle row,
so the dashed triangle must lie in $E$.}
\label{fig:p1-left-gap}
\end{figure}

%% file: figures/pattern1-interior.tex
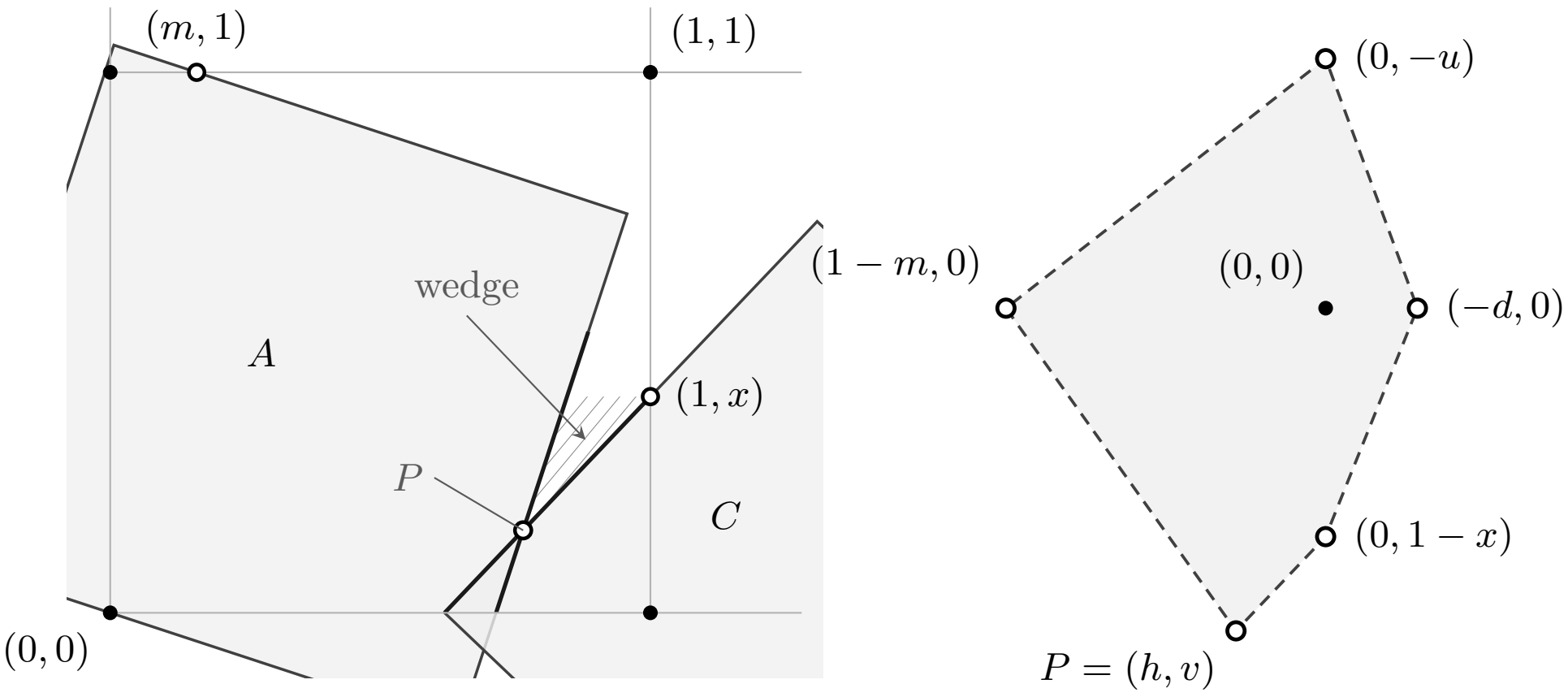
\begin{figure}[htbp]
\centering
\begin{tikzpicture}[font=\small,>=stealth,
    sq/.style={fill=black!6,fill opacity=0.8,draw=black!75,line width=0.65pt},
    supp/.style={line width=0.95pt,black!90},
    dim/.style={thin,black!65}]
  \begin{scope}[x=4.4cm,y=4.4cm]
    \begin{scope}
      \clip (-0.08,-0.12) rectangle (1.32,1.16);
      \filldraw[sq] (-0.3053,0.1003) -- (0.0067,1.0504)
                 -- (0.9568,0.7383) -- (0.6447,-0.2117) -- cycle;
      \filldraw[sq] (1.3432,-0.6897) -- (0.6190,0.0000)
                 -- (1.3087,0.7241) -- (2.0328,0.0345) -- cycle;

      \begin{scope}
        \clip (0.7644,0.1526) -- (0.8456,0.4000) -- (1.0000,0.4000) -- cycle;
        \foreach \t in {0.65,0.68,...,1.15} {
          \draw[black!45,very thin] (\t,0.12) -- (\t+0.25,0.42);
        }
      \end{scope}
      \draw[supp] (0.7143,0) -- (0.885,0.52);
      \draw[supp] (0.6190,0) -- (1.0000,0.4000);
    \end{scope}

    \draw[gray!60,thin] (0,0) -- (1.28,0) (0,1) -- (1.28,1)
                        (0,0) -- (0,1.12) (1,0) -- (1,1.12);

    \foreach \pt in {(0,0),(0,1),(1,0),(1,1)} {\fill \pt circle (1.7pt);}

    \filldraw[fill=white,draw=black,line width=0.85pt] (0.7644,0.1526) circle (1.9pt);
    \filldraw[fill=white,draw=black,line width=0.85pt] (0.1600,1) circle (1.8pt);
    \filldraw[fill=white,draw=black,line width=0.85pt] (1,0.4000) circle (1.8pt);

    \node at (0.28,0.48) {$A$};
    \node at (1.14,0.18) {$C$};
    \node[above=2pt] at (0.16,1) {$(m,1)$};
    \node[right=2pt] at (1,0.40) {$(1,x)$};
    \draw[dim] (0.7644,0.1526) -- (0.60,0.25) node[left=-1pt] {$P$};
    \draw[dim,->] (0.66,0.55) node[above=-1pt] {wedge} -- (0.88,0.32);
    \node[below left=1pt] at (0,0) {$(0,0)$};
    \node[above right=1pt] at (1,1) {$(1,1)$};
    \node at (0.60,-0.22) {(a) Inward supports in $[0,1]^2$};
  \end{scope}

  \begin{scope}[shift={(6.8cm,-0.62cm)},x=3.1cm,y=3.1cm]
    \draw[gray!60,thin] (0.16,1) -- (1.2410,1) (1,0.4) -- (1,1.6552);

    \filldraw[fill=black!5,draw=black!75,densely dashed,line width=0.7pt]
      (0.1600,1) -- (0.7644,0.1526) -- (1,0.4000) -- (1.2410,1) -- (1,1.6552) -- cycle;

    \fill (1,1) circle (1.7pt) node[above left=1pt] {$(0,0)$};

    \foreach \pt in {(0.1600,1),(0.7644,0.1526),(1,0.4000),(1,1.6552),(1.2410,1)} {
      \filldraw[fill=white,draw=black,line width=0.9pt] \pt circle (2.0pt);
    }

    \node[above left=2pt] at (0.16,1) {$(1-m,0)$};
    \node[below left=1pt] at (0.7644,0.1526) {$P=(h,v)$};
    \node[right=3pt] at (1,0.40) {$(0,1-x)$};
    \node[right=3pt] at (1,1.6552) {$(0,-u)$};
    \node[right=3pt] at (1.2410,1) {$(-d,0)$};
    \node at (0.76,-0.11) {(b) Five forced points of $D$};
  \end{scope}
\end{tikzpicture}
\caption{Five points forced into $D$ in pattern~1. (a) Only $D$ can
cover the hatched wedge, hence its tip $P$. (b) Coordinates increase
leftward and downward from the center. Here $x=0.40$, $m=0.16$,
$e=0.03$ and the illustrative reaches are $u=0.6552$, $d=0.2410$.}
\label{fig:p1-interior}
\end{figure}

%% file: sections/pattern3-simple.tex
\section{Pattern 3}\label{sec:pattern3}

The two pairs on the vertical sides make this pattern different from
pattern~1. In particular, the bottom midpoint now has its own square
$B$. We must determine how much of the bottom edge it covers and how
far it can reach toward the center.

Suppose six oblique unit squares cover $[0,2]^2$ with assignments
\[
 A:(0,0),(0,1),\quad G:(0,2),(1,2),\quad C:(2,0),(2,1),
 \qquad B:(1,0),\quad E:(1,1),\quad I:(2,2).
\]
If $(2,1)\in I$, assign $(2,1),(2,2)$ to $I$ and leave the bottom-right
corner alone in $C$. This gives pattern~1 up to symmetry, which
\cref{sec:pattern1} excludes. Hence $(2,1)\notin I$.

\subsection{The vertical sides}

We show that neither vertical side needs help from the square $E$
assigned to the center. If one side had a gap, $E$ would have to
reach that side, limiting how much of the interior it could cover.
Use the three-ray weights of \cref{lem:three-rays} with $q=K$ and put
$p=\rho q$. Thus $\sigma=\sqrt2p$, $\omega=\sqrt2q-1$ and
$M=p+q=1+\omega$.

\begin{lemma}\label{p3:vertical}
$A,G$ cover the left side and $C,I$ cover the right side.
\end{lemma}
\begin{proof}
Only $E$ can fill a gap between the corner squares above a side
midpoint, by the assigned pairs and the distance from $(1,0)$.
By \cref{lem:side-gap}, reflected for a right gap, $E$ misses the
opposite side, the bottom and the far half of the top. Patterns~2
and~4 exclude the midpoint on the gap side from $E$. Take this midpoint as
the origin and direct the first axis toward the center. Then $E$
contains $(1,0)$ and a point $(0,y)$ with $y>0$ but misses $(0,0)$,
as required in \cref{p3:gap-capacity}.

Assign the following densities to the twelve unit grid segments
(in left/right or lower/upper order). The last column bounds the
four corner squares' masses.
\[
\begin{array}{c|ccc|ccc|c}
 \text{gap}&y=0&y=1&y=2&x=0&x=1&x=2&(A,G,C,I)\\ \hline
 L&(\sigma,1)&(p,1)&(0,1)&(0,q)&(\omega,q)&(0,q)&(\sigma,q,1,1+q)\\
 R&(1,\sigma)&(1,p)&(0,p)&(0,q)&(\omega,q)&(0,q)&(1,q,\sigma,M)
\end{array}
\]
For $A,C$ use \cref{eq:pair-K,eq:pair-sqrt}, multiplying the latter
by $p$ since $q=(1+\sqrt2)p$. For $G$ multiply \cref{eq:pair-K} by
$q$, as its extension has weight at most $1<qK$. Thus the bound for
$G$ and the bound of one for $A$ or $C$ are strict. The counted
horizontal chords of $I$ total at most one by \cref{lem:parallel} or
the top-right segment length. Its vertical chords satisfy the same
bound since $(2,1)\notin I$, and in the right-gap row it misses the
middle-left segment by distance. In either row, subtracting the four bounds from the total weight of
the twelve edges leaves $2M$. Since two of the bounds are strict,
$B\cup E$ must contribute more than $2M$.

We count $B\cup E$ according to the position of $B$.
The contribution of $E$ is at most $M$ by \cref{p3:gap-capacity}.
If $B$ misses the middle row, its only contributions come from its
two bottom arms and the segment above $v_{10}$. Their weights are
$\sigma,1,\omega$ in the appropriate order, so \cref{lem:three-rays}
bounds its contribution by $M$. If it
meets that row but excludes the center, its horizontal chords total
less than one and its central mass is at most $\omega=M-1$.

It remains to consider $v_{11}\in B$. Assign the lower central segment
to $B$. Its weight is $\omega$.
On each middle ray and the upper central ray, assign the union of
$B,E$ to the square reaching farther. The contribution assigned to $E$ is
still at most $M$. If a middle ray goes to $E$,
the complete-chord inequality of \cref{lem:pair} bounds the remaining
bottom, middle and upper central mass of $B$ by less than one. If the
upper ray goes to $E$, use \cref{lem:parallel} instead. In either case
$B,E$ contribute at most $2M$. If all three rays go to $B$, apply the
complete-chord bound to the middle arm of weight one and add at most
$p$ for its other middle arm. Then $B$ contributes less than $M+p$,
and $E$ contributes at most $q\ell+pT<q$ by \cref{p3:gap-capacity}.
Again the target mass cannot be reached.
\end{proof}

\subsection{Which boundary segments can the center square meet?}

\paragraph{At most three squares meet a side.}
Suppose four squares meet one side. Put $b=4/7<2-\sqrt2$. Every
point of the strip of width $b$ along the opposite side is at distance
at least $2-b>\sqrt2$ from the first side. The remaining two squares
must therefore cover this entire $2\times b$ strip. No square can
meet both short ends, which are two units apart. Thus each of the
two squares covers one whole short end. At that
end let $f_0,f_1$ be its reaches along the two long edges, reflecting
across the horizontal midline if necessary so that $0<s\le c$.
In coordinates measured inward from that end, the four points
$(0,0),(0,b),(f_0,0),(f_1,b)$ lie in the square. Their projections
give $cf_0\le1$, $cf_1+sb\le1$ and $sf_0+cb\le1$.
Thus $f_0+f_1\ge2$ would require both $b\le2(1-c)/s$ and
$b\le c+s-2cs$. For an angle at most $\pi/6$ the first right side
is at most $2\tan(\pi/12)=4-2\sqrt3<b$. For a larger angle the
second is at most its value $1/2$ at $\pi/6$, since
$1+(c+s)-(c+s)^2$ decreases with $c+s$. Each end contributes less
than two, leaving the long edges uncovered.

\paragraph{The corner squares and the bottom gap.}
Since $A,B,C$ meet the bottom, $E$ misses it.
Normalize $A,C,G$ by \cref{lem:normalization}, preserving their target
coverage. Denote by $h_A,h_C$ the lengths covered along the bottom
from the left and right corners. We call these lengths the bottom
legs. Write $m,n$ for the corresponding middle arms and $e,z$ for
the upward extensions. For $G$ let $g_L$ denote its reach down the
left side, $p_G$ its downward reach on the central column, and $w$
its extension to the right along the top. Thus
\begin{equation}\label{p3:corner-data}
 h_A=g(m)-k(m)e,\quad e\le\min\{r(m),f(m)\},\qquad
 h_C=g(n)-k(n)z,\quad z\le\min\{r(n),f(n)\}.
\end{equation}
Here $0<m,n<1$ and $e,z\le\rho<5/12$ by diameter. Since
$g_L=g(p_G)-k(p_G)w\ge1-e$, we have
\[
 p_G\le\varphi(e)<5/19,\qquad w\le r(p_G)\le\tau(e)\le5e/14<3/20.
\]
In particular $e>0$, since $g_L<1$. Put $L=1-h_A$, $R=1-h_C$ and
$D=L+R$. The closed bottom gap from $(1-L,0)$ to $(1+R,0)$ belongs
to $B$, with $0<L,R\le1$. Only $B,E$ cover the central segment
below $(1,1)$, by \cref{lem:parallel} for $A,C,G$ and distance for $I$.
Thus if $B$ misses the middle row, the upper endpoint $(1,b)$ of
its central chord belongs to $E$, with $0<b<1$ and $Db\le1$ by area.

\begin{lemma}\label{p3:no-top}
$E$ misses the top, which is covered by $G,I$.
\end{lemma}
\begin{proof}
We have $m+w<\varphi(L)$ and $n\le\varphi(R)$. Indeed,
$L=2m/(1+m)+k(m)e$ and $\varphi'(x)>1/2$ for $x>0$ give
$\varphi(L)>m+k(m)e/2$, since $e>0$. If $m\le\rho$, then $e\le mk(m)$ and $m(1+k(m))\le2\rho$ give
$e\le k(m)/(1+k(m))$. Otherwise $e<1/2\le k(m)/(1+k(m))$.
Thus $w\le\tau(e)\le k(m)e/2$. The formula for $R$ gives $n\le\varphi(R)$.

Suppose $E$ meets the top. For its normal components put
$W=c+s\in(1,\sqrt2]$. Its chords on the top and middle rows total
$V=2/(W+1)<1$ by \cref{lem:parallel}. On the middle row and the
top-right unit segment, $A,C,G,E,I$ contribute at most $m,n,w,V,1$,
respectively (use \cref{lem:parallel} for $I$). The measured segments have total length three.
If $B$ meets the middle row, its bottom chord has length at least $D$,
so its middle chord has length less than $1-D$.
Since $m+n+w\le\varphi(L)+\varphi(R)\le L+R=D$, the six squares
cover length less than three.

If $B$ misses the middle row, the common point $(1,b)$ of $B,E$
and the top contact of $E$ show that $2-b$ is at most the vertical
span $W$ of $E$. Thus $b\ge2-W\ge2-\sqrt2$.
Write $x=\max(L,R)$, $y=\min(L,R)$ and $\sigma_0=2-\sqrt2$.
Applied to the bottom gap and $(1,b)$ in $B$, \cref{lem:three-rays} at $q=1$ gives
$x+\sigma_0 y\le1+\rho(1-b)\le2\sigma_0$. In particular $x\le\sigma_0(2-y)$, so $x\varphi(y)\le\sigma_0y$.
Since $x+x\varphi(y)-\varphi(x)-\varphi(y)=(1-x)(\varphi(x)-\varphi(y))\ge0$,
we can compare the required length $2-V$ with the available
length $m+n+w$. Using $\rho\le1/(1+W)$ in the last step gives
\[
 2-V\le m+n+w<\varphi(L)+\varphi(R)
 \le x+\sigma_0y\le1+\rho(W-1)\le1+\frac{W-1}{W+1}=2-V .
\]
\end{proof}

Thus $I$ covers a top segment of length at least $1-w$ and its middle
chord has length at most $w$. Let $U$ be the upward reach of $E$ from
the center. Define $e_B$ similarly for $B$ if it contains the center,
and set $e_B=0$ otherwise. Since $B$ contains $(1,0)$, $e_B\le\rho$.

\begin{lemma}\label{p3:bridge}
The upper central ray covered by $B,E$ has length
$V=\max(U,e_B)\ge1-\varphi(\max\{e,z+w\})$.
\end{lemma}
\begin{proof}
If $V+p_G\ge1$, use $p_G\le\varphi(e)$. Otherwise there is a gap
on the central column between the upper endpoint reached by $B,E$
and the lower endpoint reached by $G$. Only $I$ can cover it. In left/down coordinates from $(2,2)$
it contains $(0,0),(1-w,0),(0,1-z),(1,p_G),(1,1-V)$.
Its projection widths, with $a=(1-c)/s$, give
\[
 1-V\le a\le\varphi(p_G+z),\qquad
 P(a):=(2-z)a^2-2(1-w)a+z\ge0 .
\]
For the first bound, compare $(1,1-V)$ with the origin on the first
normal. For the second, compare $(1,p_G)$ with $(0,1-z)$ on the
second normal. This gives $c+s(1-V)\le1$ and $s+c(1-z-p_G)\le1$.
The other two boundary points give $s(1-w)+c(1-z)\le1$. Substituting
$c=(1-a^2)/(1+a^2)$ and $s=2a/(1+a^2)$ into the last inequality
gives the quadratic constraint. The bounds $p_G<5/19$ and
$z<5/12$ imply $a\le\varphi(5/19+5/12)=155/301<3/5$. Also
$P(3/5)=-12/25+16z/25+6w/5\le-1/30$.
For $q=z+w\le17/30$, substitution gives
$(2-q)^2P(\varphi(q))=-2w(q^2-4q+2)\le0$.
Here $q^2-4q+2$ is positive because $q\le17/30<2-\sqrt2$.
The convex quadratic $P$ is therefore negative strictly between
$\varphi(q)$ and $3/5$. Since $P(a)\ge0$ and $a<3/5$, we have
$1-V\le a\le\varphi(q)$, as required.
\end{proof}

\input{figures/pattern3-bridge.tex}

\begin{lemma}\label{p3:bottom-below}
$B$ misses the middle row and $D>1$.
\end{lemma}
\begin{proof}
Suppose $B$ meets the middle row or that $D\le1$. In the first
case its contribution to the bottom gap and the middle row totals
less than one by \cref{lem:parallel}. In the second case, if it
misses the middle row, the gap alone has length at most one.
The gap and the middle row have total length $D+2$. On these segments
$A,C,I$ contribute at most $m,n,w$ respectively, and $G$ contributes
nothing. Thus the middle chord of $E$ has length at least
$D+1-m-n-w$.
The pair bounds $h_A+m+Ke<1$ and $h_C+n+Kz<1$ now force the middle
chord of $E$ to have length $H>1+KS-w>1+S$, where $S=e+z>0$ and
$K-5/14>1$. Thus $S<\rho<1/2$. Since $w\le e$, \cref{p3:bridge}
gives $V\ge1-\varphi(S)>2/3>e_B$, so $V=U$.
The middle chord and the upper endpoint would span a triangle of
doubled area $HU>(1+S)(1-\varphi(S))=1+S(1-2S)/(2-S)>1$.
\end{proof}

Since $B$ misses the middle row, $e_B=0$ and hence $V=U$. The rightward middle reach $R_E$ of $E$ satisfies
$R_E\ge1-n-w$ by the middle chord bound for $I$.
If $R_E+n<1$, then $I$ bridges that gap and contains
$(n,1),(1-R_E,1),(1-w,0),(0,0)$ in its local coordinates.
Comparing $(1-R_E,1)$ with the origin gives $c(1-R_E)+s\le1$.
Comparing $(n,1)$ with $(1-w,0)$ on the other normal gives
$c+s(1-w-n)\le1$. Hence $(1-c)/s\ge1-n-w$, and applying $g$ yields
$1-R_E\le(1-s)/c\le\varphi(n+w)$. In either case
$R_E\ge1-\max\{n,\varphi(n+w)\}$.

\begin{lemma}\label{p3:small-arms}
Both middle arms $m,n$ exceed $1/100$.
\end{lemma}
\begin{proof}
Suppose $t=\min(m,n)\le1/100$ and put $d=1-\max(m,n)$.
We first show that the larger arm must then be close to one. The
other squares cover at most $m+n+w$ on the middle row, and
$2-m-n-w=1+d-t-w$.
The middle chord of $E$ has length at least $Q=1+d-t-w$, so
$Q\le\sqrt2$ and $QU\le1$. In particular
$d\le\rho+t+w<7/12$. For $x\le17/30$,
$\sqrt2\,\varphi(x)\le x$. Also
$w+\sqrt2\,\varphi(e)\le(5/14+12\sqrt2/19)e<13e/10$.
Thus \cref{p3:bridge} bounds $w+Q(1-U)$ by the larger of
$13e/10$ and $z+2w\le z+5e/7$. It follows that
\[
 d\le t+w+Q(1-U)\le t+\tfrac{13}{10}(e+z)
 \le t+\tfrac{13}{10}\left(r(t)+\frac{d^2}{2(1-d)}\right).
\]
The last step uses $r(t)$ and $f(1-d)$ from \cref{p3:corner-data}.
Since $r(t)\le3t^2$, $d<7/12$ gives
$d\le(26/25)t+(91/100)d$, hence $d<12t<1/8$.
Substituting $d<1/8$ back into the same bound gives
$d\le(26/25)t+(13/140)d$, hence $d<2t$.

Now the upper bound on each extension is quadratic in $t$.
For the shorter arm use $r(t)\le3t^2$, and for the longer use
$f(1-d)=d^2/(2(1-d))\le 2t^2/(1-2t)$. Consequently $e,z\le3t^2$, $w\le\tau(3t^2)\le5t^4$, and
$U\ge1-\varphi(3t^2+5t^4)\ge1-4t^2$.
On the small-arm side $E$ has middle reach $F\ge1-t-w\ge1-1.1t$.
Moreover
\[
 D\ge2-g(t)-g(1-d)=1+\frac{2t}{1+t}-\frac d{2-d}
 >1+t\frac{1-3t}{1-t^2}>1+0.97t .
\]
Since $(1,b)\in E$ and $Db\le1$, its downward reach $v$ exceeds $0.9t$.
Rotate and reflect the three reaches $v,U,F$ into the left, right and
upper rays of \cref{lem:three-rays}. With $q=1$ it gives
$(1-\rho)v+U+\rho F\le\sqrt2$. The left side exceeds
$\sqrt2+t(0.9-2\rho-4t)>\sqrt2$, a contradiction.
\end{proof}

\subsection{Points forced into the center square}\label{sec:p3-interior}

The center square $E$ must also cover points away from the two
midlines. To locate them, consider a horizontal line in either
lower cell. Measure the horizontal coordinate $\xi$ inward from
the nearer vertical side of the target. Thus $\xi=x$ in the left
cell and $\xi=2-x$ in the right cell. For the adjacent corner square put $(j,q)=(m,e)$ on the
left and $(j,q)=(n,z)$ on the right. Its bottom leg is
$b=g(j)-k(j)q$. At height $Y$, the two strips of
\cref{lem:normalization} give
\begin{equation}\label{eq:p3-corner-supports}
 \xi\le b+k(j)Y,\qquad \xi\le j+(1-Y)/k(j).
\end{equation}
Write $b'$ for the opposite bottom leg. The square $B$ covers the bottom
gap from $b$ to $2-b'$ in these coordinates, of length $D=2-b-b'>1$.
Choose a unit side normal $(c,s)$ of $B$ with $c,s\ge0$.
The projections of the gap on its two side normals have lengths $Dc,Ds$,
so $\max(c,s)\le1/D$. The range of $y-\xi$ on $B$ has length
$|c-s|+c+s=2\max(c,s)\le2/D$. Comparing a point $(\xi,Y)\in B$
with the far endpoint $(2-b',0)$ therefore gives
\begin{equation}\label{eq:p3-row-exclusion}
 \xi\ge2-b'+Y-2/D .
\end{equation}

Fix $Y=5/8$. Suppose $X<1$ bounds the adjacent corner's reach at
height $Y$ and $X<2-b'+Y-2/D$.
Points with $\xi$ slightly larger than $X$ lie beyond the corner
square and still
violate \cref{eq:p3-row-exclusion}. The opposite corner and $G$ miss
the open lower cell by their assigned pairs. The top segment of $I$
has length at least $1-w>4/5$. A point at height $5/8$ would span with
it a triangle of doubled area greater than $(4/5)(11/8)>1$.
Thus $E$ covers those points and contains $(X,Y)$ by closedness.
The same argument applies in the reflected coordinates of the right
cell. The choice $Y=5/8$ gives each such point a vertical distance
of $3/8$ from the middle row.

\input{figures/lower-cell-row.tex}

\subsection{Testing the midlines and the additional row}\label{sec:p3-sat}
We have bounds on four reaches of $E$ and a way to find up to two
additional points in the lower cells. We now test whether one orientation
of $E$ can accommodate all these requirements. We use intervals for five
parameters, and call their Cartesian product a \emph{box}. All estimates
in a box must hold for every possible cover with parameters in that box.

\paragraph{Bounds for the corner squares.}
Use $t=\tan(\theta/2)$ for a first-quadrant normal of $E$ at angle
$\theta$, the arms $m,n$ and bottom legs $h_A,h_C$. Their ranges are $[0,1]$
for $t,h_A,h_C$ and $[1/100,1]$ for the arms by \cref{p3:small-arms}.
In a lower corner write $j$ for the middle arm, $h$ for the
bottom leg and $q$ for the upward extension. Within a box write $[l,b]$ for either arm interval and $[h^-,\bar h]$
for its leg interval. Since $h=g(j)-k(j)q$, where $q\ge0$ is the
extension, replace $\bar h$ by $H=\min(\bar h,g(l))$. Both factors
in $q=(g(j)-h)\beta(j)$, $\beta(j)=(1-j^2)/(2j)$, are nonnegative and at most
their values at $l,h^-$. Together with \cref{p3:corner-data} this gives
\[
 q\le q^+=\min\{(g(l)-h^-)\beta(l),\ 5/12,\ r(b)\}.
\]
For $b\ge1/2$ omit the last term, since $r(1/2)>5/12$. The upper bounds
$H_L,H_R$ for the legs give $D_-:=\max(1,2-H_L-H_R)\le D$. Discard boxes
with an empty leg interval, lower bounds on the legs summing to at least one, or
$D_-^2>2$, since $1<D\le\sqrt2$.

\paragraph{Points forced into $E$.}
Let $m_+,n_+$ be the upper arm endpoints, $e^+,z^+$ the upper
extensions, and $W=\tau(e^+)\ge w$. In this test $L,R$ denote lower bounds on the reaches of $E$,
rather than the two parts of the bottom gap. We use the following
lower bounds on the left, right, upper and lower reaches, respectively:
\[
 \begin{aligned}
 L&=1-m_+,& R&=\max\{0,1-\max(n_+,\varphi(n_++W))\},\\
 U&=1-\varphi(\max(e^+,z^++W)),& d&=1-1/D_-.
 \end{aligned}
\]
Only $A,E$ cover the middle-left segment. The right and upper bounds
follow from the reach after \cref{p3:bottom-below} and from
\cref{p3:bridge}. The upper endpoint $(1,b_0)$ of the central chord of
$B$ belongs to $E$ and satisfies $Db_0\le1$, giving the lower bound.

At $Y=5/8$, \cref{eq:p3-corner-supports} bounds the corner reach by
\[
 X=\min\!\left\{H+k(b)Y,\ \max_{j\in\{l,b\}}\bigl(j+(1-Y)\beta(j)\bigr)\right\}.
\]
The first bound uses $h\le H$ and $k(j)\le k(b)$. In the
second bound $\beta(j)=(1/j-j)/2$ is convex for $j>0$, so it suffices
to evaluate $j+(1-Y)\beta(j)$ at the two endpoints. For $b=1$ use the cell width one in place of $H+k(b)Y$.
If $H'$ bounds the opposite leg from above and $X<\min(1,2-H'+Y-2/D_-)$,
then $X$ lies strictly below the lower bound in
\cref{eq:p3-row-exclusion} for every cover in the box, since
$H'\ge b'$ and $D_-\le D$. Thus \cref{sec:p3-interior}
forces the point $(-S,-3/8)$ on the left or $(S,-3/8)$ on the right,
in centered coordinates, with $S=1-X$.

\paragraph{Projection widths.}
Write $(c,s)$ for the first-quadrant unit normal of $E$ and put
$F=\max(L+R,U+d)$. The two axial chords, and the upper endpoint paired
with each horizontal endpoint, give
\[
 F\max(c,s)\le1,\qquad Lc+Us\le1,\qquad Uc+Rs\le1 .
\]
Indeed, each chord has projection at most one on both side normals.
Pairing $(0,U)$ with a forced row point likewise gives
$Sc+(U+3/8)s\le1$ on the left or $(U+3/8)c+Ss\le1$ on the right.
All coefficients are nonnegative. For $t\in[a,b]$ the program therefore
uses the lower bounds $c\ge(1-b^2)/(1+b^2)$ and $s\ge2a/(1+a^2)$.

\paragraph{Why the finite search suffices.}
The third test, \texttt{lower-cells.smt2}, begins by bisecting each
of the five parameter intervals. This gives $2^5=32$ boxes. The
function \texttt{possible} rejects a box as soon as one of the necessary
inequalities fails. For every remaining box, \texttt{search} halves
each interval again and tests the resulting 32 smaller boxes.

The test accepts any box that survives twelve bisections in each
coordinate, even if that box contains no actual cover. Conversely,
a cover would lie in at least one of the initial boxes and in at
least one child at every step. None of these boxes could fail a
necessary inequality. Thus a cover would make the test satisfiable.
Z3 returns \texttt{unsat}, so no such sequence of boxes exists.
This excludes pattern~3.

%% file: figures/pattern3-bridge.tex
\begin{figure}[htbp]
\centering
\begin{tikzpicture}[x=3.8cm,y=3.8cm,font=\small,>=stealth,
    corner/.style={fill=black!5,draw=black!53,line width=.55pt},
    bridge/.style={fill=black!11,fill opacity=.78,draw=black!85,line width=.8pt},
    guide/.style={thin,draw=black!60}]
  \begin{scope}
    \clip (0.67,.89) rectangle (2.30,2.40);
    \filldraw[corner] (.1022194,2.3112580) -- (1.0522974,1.9992455)
      -- (.7402849,1.0491675) -- (-.2097931,1.3611800) -- cycle;
    \filldraw[corner] (2.6841855,.6516052) -- (1.9945303,1.3757432)
      -- (1.2703924,.6860880) -- (1.9600476,-.0380499) -- cycle;
    \filldraw[bridge] (1.7938656,2.3915818) -- (.9089834,1.9257668)
      -- (1.3747984,1.0408847) -- (2.2596806,1.5066997) -- cycle;
    \draw[gray!65,thin] (.71,1) -- (2.26,1) (.71,2) -- (2.26,2)
                        (1,.91) -- (1,2.35) (2,.91) -- (2,2.35);
  \end{scope}
  \draw[line width=2pt,line cap=round] (1,1.7528678) -- (1,1.84);

  \fill (1,1) circle (1.4pt) node[below left] {$(1,1)$};
  \fill (1,2) circle (1.4pt);
  \draw[guide] (.987,2.015) -- (.943,2.105)
    node[above left,inner sep=1pt] {$(1,2)$};
  \fill (2,1) circle (1.4pt) node[below right] {$(2,1)$};
  \fill (2,2) circle (1.75pt) node[above right] {$(2,2)$};
  \foreach \pt in {(1.05,2),(2,1.37),(1,1.84),(1,1.7528678)}
    \filldraw[fill=white,draw=black,line width=.8pt] \pt circle (1.7pt);

  \node at (.84,1.49) {$G$};
  \node at (1.61,1.64) {$I$};
  \node at (2.12,1.09) {$C$};
  \draw[guide] (1.065,2.017) -- (1.18,2.29)
    node[above right,inner sep=1pt] {$(1+w,2)$};
  \node[right=2pt] at (2,1.37) {$(2,1+z)$};
  \draw[guide] (.982,1.85) -- (.88,1.90)
    node[left=-1pt] {$(1,2-p_G)$};
  \draw[guide] (.982,1.744) -- (.88,1.69)
    node[left=-1pt] {$(1,1+V)$};
\end{tikzpicture}
\caption{Square $I$ bridges the bold central gap in \cref{p3:bridge}.
Here $P(a)=0$ for the quadratic in its proof, and $V=1-a$. The points $(1+w,2)$ and $(2,1+z)$ lie
on opposite sides of $I$. Its other two sides contain $(2,2)$ and $(1,1+V)$.}
\label{fig:p3-bridge}
\end{figure}
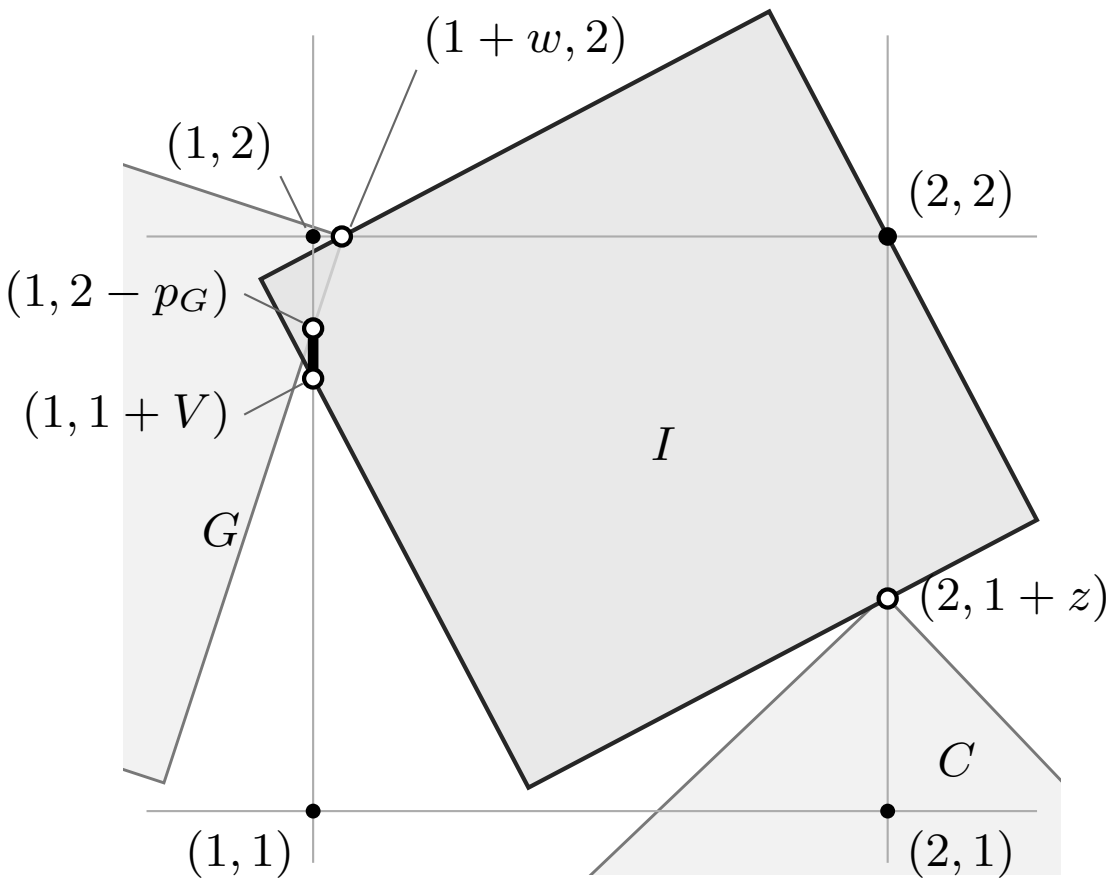

%% file: figures/lower-cell-row.tex
\begin{figure}[htbp]
\centering
\begin{tikzpicture}[x=3.3cm,y=3.3cm,font=\small]
  \draw[black!40] (0,0) rectangle (2,1);
  \draw[black!45] (1,0)--(1,1);
  \draw[black!60,dotted] (0,.625)--(1,.625);
  \node[left] at (0,.625) {$5/8$};
  \draw[black,dashed] (.085,0)--(1.085,1);
  \draw[line width=1.25pt] (.28,0)--(1.6,0);
  \fill (.28,0) circle[radius=1.2pt] node[below=1pt] {$b$};
  \fill (1.6,0) circle[radius=1.2pt] node[below=1pt] {$2-b'$};
  \fill (.54,.625) circle[radius=1.25pt] node[above left=1pt] {$(X,5/8)$};
  \node[below] at (0,0) {$0$};
  \node[below] at (1,0) {$1$};
  \node[below] at (2,0) {$2$};
\end{tikzpicture}
\caption{The bottom gap has length $D$. Its far endpoint forces $B$
to lie to the right of the dashed line $\xi=2-b'+Y-2/D$.
If the adjacent corner reaches at most $X$ on the dotted row and
$(X,5/8)$ lies to the left of the dashed line, then $(X,5/8)\in E$.}
\label{fig:forced-row}
\end{figure}
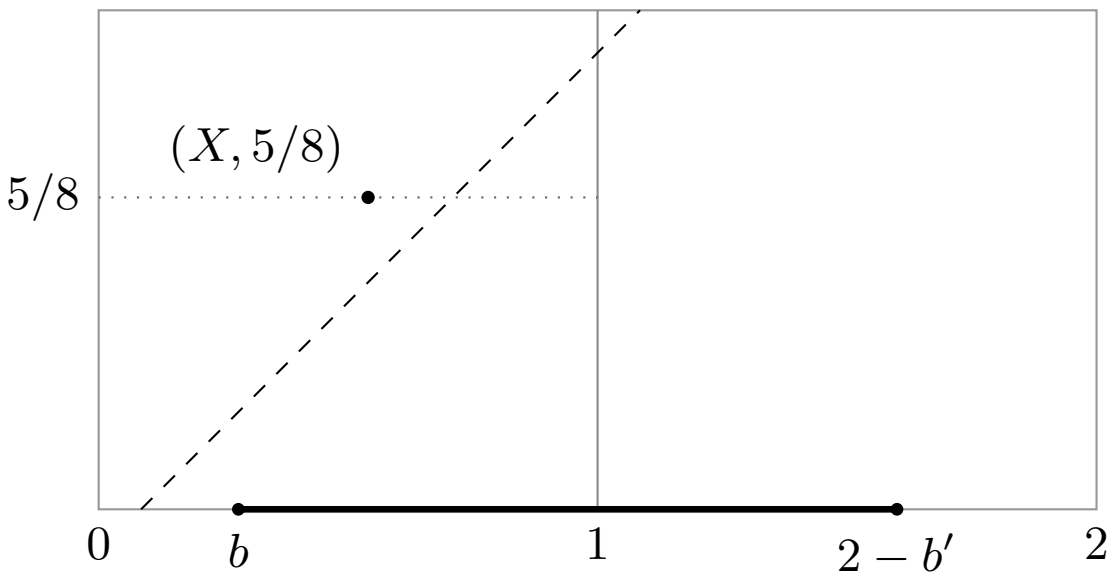

%% file: sections/conclusion.tex
\section{Completion of the proof}
\begin{proof}[Proof of \cref{thm:main}]
Suppose six oblique unit squares cover $[0,2]^2$.
By \cref{prop:center-priority} we can assign the nine grid vertices
according to one of the eleven patterns. The arguments in
\cref{sec:early} leave only patterns 1 and 3.
We excluded pattern~1 in \cref{sec:pattern1} and pattern~3 in
\cref{sec:pattern3}. Thus any six-square cover of a square of side two
has a member parallel to the target. The scaling argument following
\cref{lem:enlargement} now rules out a larger target. Four squares tile
$[0,2]^2$, so $S(6)=2$.

For completeness, we give coordinates for a seven-square cover
(cf.~Green's construction in~\cite[Fig.~3]{FP}). Put
$\delta=(\sqrt2-1)/2$ and $L=2+\delta$. Tile $[0,2]^2$ with four unit
squares and put a fifth at $[L-1,L]^2$. The only parts of $[0,L]^2$
that may still need covering lie in the rectangles
\[
  [0,L-1]\times[2,L]\qquad\text{and}\qquad
  [2,L]\times[0,L-1].
\]
Each has sides $1+\delta$ and $\delta$. Its projection onto either
diagonal direction of the coordinate grid has length
$(1+2\delta)/\sqrt2=1$. Thus a unit square centered at the center of
each rectangle and rotated by $45^\circ$ covers that rectangle.
This proves $\Pi(2)\le7$, and $S(6)=2$ gives the reverse inequality.
\end{proof}

%% file: sections/running-checks.tex
\section{Checking the computations}\label[appendix]{sec:running-checks}
Each computation asks whether a collection of necessary conditions
has a solution. A positive answer would leave the geometric case
undecided. A negative answer, reported as \texttt{unsat}, rules it out.
Here is the correspondence between the three tests and the proof.

\begin{center}
\begin{tabular}{@{}lll@{}}
\toprule
Case & Input & Conditions derived in\\
\midrule
Pattern 1, left gap & \texttt{left-gap.smt2} & \cref{sec:p1-left-gap}\\
Pattern 1, three full sides & \texttt{three-full-sides.smt2} & \cref{sec:p1-linear}\\
Pattern 3, lower cells & \texttt{lower-cells.smt2} & \cref{sec:p3-sat}\\
\bottomrule
\end{tabular}
\end{center}

The inputs use exact rational constants. For example, the SMT-LIB
numeral \texttt{0.625} denotes $5/8$. In the second test, an index
chooses an interval, not a single value of the unknown length.
In the third test, the integers in \texttt{span} specify an interval
of a partition. If its index is $i$ and the partition has $s$ parts,
its two halves have indices $2i$ and $2i+1$ in the partition with
$2s$ parts. Thus refinement does not discard values between grid points.

To repeat all three checks with Z3~4.16.0, run
\begin{center}
\texttt{z3 checks/six-squares.smt2}
\end{center}
from the source directory. The two \texttt{(reset)} commands separate
the tests. The output consists of three lines, each reading
\texttt{unsat}. To run a single test, copy its block from the filename
comment through the command beginning with \texttt{(check-sat}, including
any continuation lines. Omit the reset commands.

%% file: sections/z3-listing.tex
\section{Complete Z3 inputs}\label[appendix]{sec:z3-listing}

The first two blocks concern pattern~1, and the third concerns
pattern~3. The blocks use the SMT-LIB notation accepted by Z3.
\begin{Verbatim}[fontsize=\small]
N=$(pdfinfo paper.pdf | awk '/^Pages:/ {print $2}')
pdftotext -f "$((N-1))" -l "$N" -nopgbrk paper.pdf six-squares.smt2
z3 six-squares.smt2
\end{Verbatim}

\newgeometry{left=22mm,right=22mm,top=17mm,bottom=17mm,noheadfoot}
\pagestyle{empty}
\fvset{fontfamily=zi4,fontsize=\normalsize}
\ExplSyntaxOn
\renewcommand{\FancyVerbFormatLine}[1]{
  \str_if_in:nnTF {#1} {.smt2}
    { {\bfseries #1} }
    { \str_if_eq:eeTF {\str_head:n {#1}} {;} { {\color{black!70}#1} } {#1} }
}
\ExplSyntaxOff

\phantomsection\label{pg:z3-first}
\begin{Verbatim}
; Pattern 1, left gap  |  left-gap.smt2
(set-logic QF_NRA)
(define-fun mn ((x Real) (y Real)) Real (ite (< x y) x y))
(define-fun mx ((x Real) (y Real)) Real (ite (> x y) x y))
(define-fun phi ((x Real)) Real (/ x (- 2 x)))
(define-fun g ((x Real)) Real (/ (- 1 x) (+ 1 x)))
(define-fun k ((x Real)) Real (/ (* 2 x) (- 1 (* x x))))

(declare-const a Real)  (declare-const xi Real)
(declare-const y Real)  (declare-const w Real)
(define-fun h () Real (- (g a) xi))
(define-fun eMax () Real (mn h (mn (/ 3 20) (mx (/ xi 12) (/ (- (* 36 xi) 17) 24)))))
(define-fun dMax () Real (mn (* (k a) (+ a eMax)) (/ xi (k a))))
(define-fun S () Real (+ (phi xi) (phi (+ a eMax))))
(assert (and (< 0 a 1) (> xi 0) (> h 0)
             (<= 0 y (phi h)) (<= 0 (* (/ 139 100) w) (- h y))
             (>= (+ S y) (/ 4 7)) (>= (+ dMax w) (* (/ 7 10) (- 1 S y)))
             (=> (>= y (/ 1 2)) (<= (* 2 w) (- 1 y)))))
(check-sat)
(reset)

; Pattern 1, three full sides  |  three-full-sides.smt2
(set-logic ALL)
(define-fun lo ((a Real) (b Real)) Real (ite (< a b) a b))
(define-fun hi ((a Real) (b Real)) Real (ite (> a b) a b))
(define-fun g ((x Real)) Real (/ (- 1 x) (+ 1 x)))
(define-fun k ((x Real)) Real (/ (* 2 x) (- 1 (* x x))))
(define-fun phi ((x Real)) Real (/ x (- 2 x)))
(define-fun inv ((x Real)) Real (/ (* 2 x) (+ 1 x)))
(define-fun tau ((x Real)) Real (/ (* x x) (* 2 (- 1 x))))

; The five forced points use one orientation and the same two strip offsets.
(declare-const H Real)  (declare-const t Real)
(declare-const A Real)  (declare-const B Real)
(define-fun inside ((x Real) (y Real)) Bool
  (let ((c (- 1 (* t t))) (s (* 2 t)) (D (+ 1 (* t t))))
    (and (<= A (+ (* c x) (* s y)) (+ A D))
         (<= B (- (* c y) (* s x)) (+ B D)))))
(define-fun cell ((a Real) (b Real) (l Real) (n Real)) Bool
  (let ((e (* n (k n))) (umax (lo 1 (+ b (/ n (- 1 n))))))
    (let ((C (+ (- (g a) (* (k a) (inv l))) (phi e))))
      (let ((h (hi 0 (/ (* (k l) (- 1 b n)) (- 1 (/ (k l) (k b)))))))
        (and (<= l n) (<= 1 H (/ 99 70)) (>= H (- 2 C (phi umax)))
             (inside (- 1 n) 0)
             (inside h (+ (- 1 b) (/ h (k b))))
             (inside 0 (- 1 b))
             (inside 0 (- (inv (hi 0 (- 2 C H)))))
             (inside (- (hi 0 (- 1 (/ 1 H) (tau e)))) 0))))))

; The indices choose intervals for x and m. The chord length H stays real.
(define-fun xmark ((i Int)) Real (+ 0.01 (* 0.98 (/ i 64))))
(define-fun interior () Bool
  (exists ((i (_ BitVec 6)) (j (_ BitVec 5)))
    (let ((I (ubv_to_int i)) (J (ubv_to_int j)))
      (let ((a (xmark I)) (b (xmark (+ I 1))))
        (let ((n (lo (/ (+ J 1) 64)
                     (phi (lo (/ 5 12) (lo (* b (k b)) (tau (- 1 a))))))))
          (and (<= 0 t 1) (cell a b (/ J 64) n)))))))
(assert interior)
(check-sat-using (then (using-params elim-small-bv :max_bits 8) simplify
                       (or-else split-clause skip) qfnra-nlsat))
(reset)
; Pattern 3, lower cells  |  lower-cells.smt2
(set-logic ALL)
(declare-datatypes () ((I (iv (lo Real) (hi Real)))))
(define-fun mn ((x Real) (y Real)) Real (ite (< x y) x y))
(define-fun mx ((x Real) (y Real)) Real (ite (> x y) x y))
(define-fun g ((t Real)) Real (/ (- 1 t) (+ 1 t)))
(define-fun beta ((t Real)) Real (/ (- 1 (* t t)) (* 2 t)))
(define-fun phi ((z Real)) Real (/ z (- 2 z)))

; The bottom leg and extension of a corner square.
(define-fun leg ((m I) (h I)) I
  (iv (lo h) (mn (hi h) (g (lo m)))))
(define-fun extension ((m I) (h I)) Real
  (mn (* (- (g (lo m)) (lo h)) (beta (lo m)))
      (ite (>= (hi m) 0.5) (/ 5 12) (mn (/ 5 12) (/ (hi m) (beta (hi m)))))))

; A gap on the row at height 5/8 forces one more projection inequality.
(define-fun oblique ((m Real)) Real (+ m (* 0.375 (beta m))))
(define-fun seam ((m I) (h Real) (opp Real) (D Real) (V Real) (c Real) (s Real)) Bool
  (let ((X (mn (ite (= (hi m) 1) 1 (+ h (/ 0.625 (beta (hi m)))))
               (mx (oblique (lo m)) (oblique (hi m))))))
    (=> (< X (mn 1 (- 2.625 opp (/ 2 D))))
        (<= (+ (* (- 1 X) c) (* V s)) 1))))

(define-fun span ((i Int) (s Int) (a Real)) I
  (let ((w (/ (- 1 a) s)))
    (iv (+ a (* i w)) (+ a (* (+ i 1) w)))))
(define-fun possible ((S Int) (T Int) (M Int) (N Int) (A Int) (B Int)) Bool
  (let ((t (span T S 0)) (m (span M S 0.01)) (n (span N S 0.01)))
    (let ((h (leg m (span A S 0))) (j (leg n (span B S 0)))
          (c (/ (- 1 (* (hi t) (hi t))) (+ 1 (* (hi t) (hi t)))))
          (s (/ (* 2 (lo t)) (+ 1 (* (lo t) (lo t))))))
      (let ((D (mx 1 (- 2 (hi h) (hi j)))) (e (extension m h)) (z (extension n j)))
        (let ((w (/ (* e e) (* 2 (- 1 e)))))
          (let ((L (- 1 (hi m))) (R (mx 0 (- 1 (mx (hi n) (phi (+ (hi n) w))))))
                (U (- 1 (phi (mx e (+ z w))))))
            (and (<= (lo h) (hi h)) (<= (lo j) (hi j)) (< (+ (lo h) (lo j)) 1)
                 (<= (* D D) 2)
                 (<= (* (mx (+ L R) (- (+ U 1) (/ 1 D))) (mx c s)) 1)
                 (<= (+ (* L c) (* U s)) 1)
                 (<= (+ (* U c) (* R s)) 1)
                 (seam m (hi h) (hi j) D (+ U 0.375) c s)
                 (seam n (hi j) (hi h) D (+ U 0.375) s c))))))))

; At each refinement choose one half of each of the five intervals.
(define-fun-rec search ((j Int) (s Int) (t Int) (m Int) (n Int) (h Int) (v Int)) Bool
  (ite (<= j 0)
       (ite (not (possible s t m n h v)) false
            (or (<= s 0) (>= s 4096) (search 5 (* 2 s) t m n h v)))
       (or (search (- j 1) s m n h v (* 2 t))
           (search (- j 1) s m n h v (+ (* 2 t) 1)))))
(define-fun digit ((p Int) (place Int)) Int (mod (div p place) 2))
(assert (exists ((b (_ BitVec 5)))
          (let ((p (ubv_to_int b)))
            (search 0 2 (digit p 1) (digit p 2) (digit p 4) (digit p 8) (digit p 16)))))
(check-sat-using (then (using-params elim-small-bv :max_bits 5)
                       split-clause simplify smt))
\end{Verbatim}
\clearpage
\phantomsection\label{pg:z3-last}
\begin{Verbatim}
; Pattern 1, left gap  |  left-gap.smt2
(set-logic QF_NRA)
(define-fun mn ((x Real) (y Real)) Real (ite (< x y) x y))
(define-fun mx ((x Real) (y Real)) Real (ite (> x y) x y))
(define-fun phi ((x Real)) Real (/ x (- 2 x)))
(define-fun g ((x Real)) Real (/ (- 1 x) (+ 1 x)))
(define-fun k ((x Real)) Real (/ (* 2 x) (- 1 (* x x))))

(declare-const a Real)  (declare-const xi Real)
(declare-const y Real)  (declare-const w Real)
(define-fun h () Real (- (g a) xi))
(define-fun eMax () Real (mn h (mn (/ 3 20) (mx (/ xi 12) (/ (- (* 36 xi) 17) 24)))))
(define-fun dMax () Real (mn (* (k a) (+ a eMax)) (/ xi (k a))))
(define-fun S () Real (+ (phi xi) (phi (+ a eMax))))
(assert (and (< 0 a 1) (> xi 0) (> h 0)
             (<= 0 y (phi h)) (<= 0 (* (/ 139 100) w) (- h y))
             (>= (+ S y) (/ 4 7)) (>= (+ dMax w) (* (/ 7 10) (- 1 S y)))
             (=> (>= y (/ 1 2)) (<= (* 2 w) (- 1 y)))))
(check-sat)
(reset)

; Pattern 1, three full sides  |  three-full-sides.smt2
(set-logic ALL)
(define-fun lo ((a Real) (b Real)) Real (ite (< a b) a b))
(define-fun hi ((a Real) (b Real)) Real (ite (> a b) a b))
(define-fun g ((x Real)) Real (/ (- 1 x) (+ 1 x)))
(define-fun k ((x Real)) Real (/ (* 2 x) (- 1 (* x x))))
(define-fun phi ((x Real)) Real (/ x (- 2 x)))
(define-fun inv ((x Real)) Real (/ (* 2 x) (+ 1 x)))
(define-fun tau ((x Real)) Real (/ (* x x) (* 2 (- 1 x))))

; The five forced points use one orientation and the same two strip offsets.
(declare-const H Real)  (declare-const t Real)
(declare-const A Real)  (declare-const B Real)
(define-fun inside ((x Real) (y Real)) Bool
  (let ((c (- 1 (* t t))) (s (* 2 t)) (D (+ 1 (* t t))))
    (and (<= A (+ (* c x) (* s y)) (+ A D))
         (<= B (- (* c y) (* s x)) (+ B D)))))
(define-fun cell ((a Real) (b Real) (l Real) (n Real)) Bool
  (let ((e (* n (k n))) (umax (lo 1 (+ b (/ n (- 1 n))))))
    (let ((C (+ (- (g a) (* (k a) (inv l))) (phi e))))
      (let ((h (hi 0 (/ (* (k l) (- 1 b n)) (- 1 (/ (k l) (k b)))))))
        (and (<= l n) (<= 1 H (/ 99 70)) (>= H (- 2 C (phi umax)))
             (inside (- 1 n) 0)
             (inside h (+ (- 1 b) (/ h (k b))))
             (inside 0 (- 1 b))
             (inside 0 (- (inv (hi 0 (- 2 C H)))))
             (inside (- (hi 0 (- 1 (/ 1 H) (tau e)))) 0))))))

; The indices choose intervals for x and m. The chord length H stays real.
(define-fun xmark ((i Int)) Real (+ 0.01 (* 0.98 (/ i 64))))
(define-fun interior () Bool
  (exists ((i (_ BitVec 6)) (j (_ BitVec 5)))
    (let ((I (ubv_to_int i)) (J (ubv_to_int j)))
      (let ((a (xmark I)) (b (xmark (+ I 1))))
        (let ((n (lo (/ (+ J 1) 64)
                     (phi (lo (/ 5 12) (lo (* b (k b)) (tau (- 1 a))))))))
          (and (<= 0 t 1) (cell a b (/ J 64) n)))))))
(assert interior)
(check-sat-using (then (using-params elim-small-bv :max_bits 8) simplify
                       (or-else split-clause skip) qfnra-nlsat))
(reset)
; Pattern 3, lower cells  |  lower-cells.smt2
(set-logic ALL)
(declare-datatypes () ((I (iv (lo Real) (hi Real)))))
(define-fun mn ((x Real) (y Real)) Real (ite (< x y) x y))
(define-fun mx ((x Real) (y Real)) Real (ite (> x y) x y))
(define-fun g ((t Real)) Real (/ (- 1 t) (+ 1 t)))
(define-fun beta ((t Real)) Real (/ (- 1 (* t t)) (* 2 t)))
(define-fun phi ((z Real)) Real (/ z (- 2 z)))

; The bottom leg and extension of a corner square.
(define-fun leg ((m I) (h I)) I
  (iv (lo h) (mn (hi h) (g (lo m)))))
(define-fun extension ((m I) (h I)) Real
  (mn (* (- (g (lo m)) (lo h)) (beta (lo m)))
      (ite (>= (hi m) 0.5) (/ 5 12) (mn (/ 5 12) (/ (hi m) (beta (hi m)))))))

; A gap on the row at height 5/8 forces one more projection inequality.
(define-fun oblique ((m Real)) Real (+ m (* 0.375 (beta m))))
(define-fun seam ((m I) (h Real) (opp Real) (D Real) (V Real) (c Real) (s Real)) Bool
  (let ((X (mn (ite (= (hi m) 1) 1 (+ h (/ 0.625 (beta (hi m)))))
               (mx (oblique (lo m)) (oblique (hi m))))))
    (=> (< X (mn 1 (- 2.625 opp (/ 2 D))))
        (<= (+ (* (- 1 X) c) (* V s)) 1))))

(define-fun span ((i Int) (s Int) (a Real)) I
  (let ((w (/ (- 1 a) s)))
    (iv (+ a (* i w)) (+ a (* (+ i 1) w)))))
(define-fun possible ((S Int) (T Int) (M Int) (N Int) (A Int) (B Int)) Bool
  (let ((t (span T S 0)) (m (span M S 0.01)) (n (span N S 0.01)))
    (let ((h (leg m (span A S 0))) (j (leg n (span B S 0)))
          (c (/ (- 1 (* (hi t) (hi t))) (+ 1 (* (hi t) (hi t)))))
          (s (/ (* 2 (lo t)) (+ 1 (* (lo t) (lo t))))))
      (let ((D (mx 1 (- 2 (hi h) (hi j)))) (e (extension m h)) (z (extension n j)))
        (let ((w (/ (* e e) (* 2 (- 1 e)))))
          (let ((L (- 1 (hi m))) (R (mx 0 (- 1 (mx (hi n) (phi (+ (hi n) w))))))
                (U (- 1 (phi (mx e (+ z w))))))
            (and (<= (lo h) (hi h)) (<= (lo j) (hi j)) (< (+ (lo h) (lo j)) 1)
                 (<= (* D D) 2)
                 (<= (* (mx (+ L R) (- (+ U 1) (/ 1 D))) (mx c s)) 1)
                 (<= (+ (* L c) (* U s)) 1)
                 (<= (+ (* U c) (* R s)) 1)
                 (seam m (hi h) (hi j) D (+ U 0.375) c s)
                 (seam n (hi j) (hi h) D (+ U 0.375) s c))))))))

; At each refinement choose one half of each of the five intervals.
(define-fun-rec search ((j Int) (s Int) (t Int) (m Int) (n Int) (h Int) (v Int)) Bool
  (ite (<= j 0)
       (ite (not (possible s t m n h v)) false
            (or (<= s 0) (>= s 4096) (search 5 (* 2 s) t m n h v)))
       (or (search (- j 1) s m n h v (* 2 t))
           (search (- j 1) s m n h v (+ (* 2 t) 1)))))
(define-fun digit ((p Int) (place Int)) Int (mod (div p place) 2))
(assert (exists ((b (_ BitVec 5)))
          (let ((p (ubv_to_int b)))
            (search 0 2 (digit p 1) (digit p 2) (digit p 4) (digit p 8) (digit p 16)))))
(check-sat-using (then (using-params elim-small-bv :max_bits 5)
                       split-clause simplify smt))
\end{Verbatim}

%% file: references.bib
@mastersthesis{Boonrit,
  author = {Amonthep Boonrit},
  title  = {Covering a large square with unit squares},
  school = {Chulalongkorn University},
  year   = {2025},
  doi    = {10.58837/chula.the.2025.765}
}

@misc{DLT,
  author = {Gy{\"o}rgy D{\'o}sa and Zsolt L{\'a}ngi and Zsolt Tuza},
  title  = {Covering a square by congruent squares},
  year   = {2026},
  eprint = {2601.16535v3}
}

@article{FP,
  author  = {Erich Friedman and David Paterson},
  title   = {Covering squares with unit squares},
  journal = {Geombinatorics},
  volume  = {15},
  pages   = {130--137},
  year    = {2006},
  url     = {https://erich-friedman.github.io/papers/covering/covering.html}
}

@article{J,
  author  = {Janusz Januszewski},
  title   = {A note on covering a square of side length {$2+\varepsilon$} with unit squares},
  journal = {The American Mathematical Monthly},
  volume  = {116},
  number  = {2},
  pages   = {174--178},
  year    = {2009},
  doi     = {10.1080/00029890.2009.11920925}
}

@inproceedings{Z3,
  author    = {Leonardo de Moura and Nikolaj Bj{\o}rner},
  title     = {{Z3}: An Efficient {SMT} Solver},
  booktitle = {Tools and Algorithms for the Construction and Analysis of Systems},
  pages     = {337--340},
  year      = {2008},
  doi       = {10.1007/978-3-540-78800-3_24}
}

@article{Soifer,
  author  = {Alexander Soifer},
  title   = {Covering a square of side {$n+\varepsilon$} with unit squares},
  journal = {Journal of Combinatorial Theory, Series A},
  volume  = {113},
  number  = {2},
  pages   = {380--383},
  year    = {2006},
  doi     = {10.1016/j.jcta.2005.08.005}
}

@misc{Sriswasdi,
  author = {Sira Sriswasdi},
  title  = {On the covering of {$n+\epsilon$} square with {$n^2+1$} unit squares for {$n\geq 4$}},
  year   = {2026},
  eprint = {2609.15876v1}
}

@article{SoiferI,
  author  = {Alexander Soifer},
  title   = {Cover-up squared},
  journal = {Geombinatorics},
  volume  = {14},
  number  = {4},
  pages   = {221--226},
  year    = {2005}
}

@article{SoiferII,
  author  = {Alexander Soifer},
  title   = {Cover-up squared {II}},
  journal = {Geombinatorics},
  volume  = {15},
  number  = {1},
  pages   = {28--31},
  year    = {2005}
}

@article{ConwaySoifer,
  author  = {John H. Conway and Alexander Soifer},
  title   = {Covering a triangle with triangles},
  journal = {The American Mathematical Monthly},
  volume  = {112},
  number  = {1},
  pages   = {78},
  year    = {2005}
}

@article{BaekLee,
  author  = {Jineon Baek and Seewoo Lee},
  title   = {An equilateral triangle of side {$>n$} cannot be covered by {$n^2+1$} unit equilateral triangles homothetic to it},
  journal = {The American Mathematical Monthly},
  volume  = {132},
  number  = {2},
  pages   = {113--121},
  year    = {2025},
  doi     = {10.1080/00029890.2024.2416882}
}

@article{KS06,
  author  = {Dmytro Karabash and Alexander Soifer},
  title   = {A sharper upper bound for cover-up squared},
  journal = {Geombinatorics},
  volume  = {16},
  number  = {1},
  pages   = {219--226},
  year    = {2006}
}

@article{KS08,
  author  = {Dmytro Karabash and Alexander Soifer},
  title   = {Note on covering square with equal squares},
  journal = {Geombinatorics},
  volume  = {18},
  number  = {1},
  pages   = {13--17},
  year    = {2008}
}

@article{Bridge,
  author  = {Alexander Soifer},
  title   = {Building a bridge {III}: From problems of mathematical olympiads to open problems of mathematics},
  journal = {Mathematics Competitions},
  volume  = {23},
  number  = {1},
  pages   = {27--38},
  year    = {2010},
  url     = {https://www.wfnmc.org/mc20101.pdf}
}

@article{CG09,
  author  = {Fan Chung and Ron Graham},
  title   = {Packing equal squares into a large square},
  journal = {Journal of Combinatorial Theory, Series A},
  volume  = {116},
  number  = {6},
  pages   = {1167--1175},
  year    = {2009},
  doi     = {10.1016/j.jcta.2009.02.005}
}

@misc{WDL,
  author  = {Shuang Wang and Tian Dong and Jiamin Li},
  title   = {A new result on packing unit squares into a large square},
  year    = {2016},
  eprint  = {1603.02368v2}
}

@article{CG20,
  author  = {Fan Chung and Ron Graham},
  title   = {Efficient packings of unit squares in a large square},
  journal = {Discrete \& Computational Geometry},
  volume  = {64},
  number  = {3},
  pages   = {690--699},
  year    = {2020},
  doi     = {10.1007/s00454-019-00088-9}
}

@article{AB,
  author  = {Marat Z. Arslanov and Hong Duc Bui},
  title   = {Note on ``{Efficient Packings of Unit Squares in a Large Square}''},
  journal = {Discrete \& Computational Geometry},
  volume  = {76},
  number  = {2},
  pages   = {805--812},
  year    = {2026},
  doi     = {10.1007/s00454-025-00767-w}
}

@article{DGN,
  author  = {Sandip Das and Partha P. Goswami and Subhas C. Nandy},
  title   = {Smallest {$k$}-point enclosing rectangle and square of arbitrary orientation},
  journal = {Information Processing Letters},
  volume  = {94},
  number  = {6},
  pages   = {259--266},
  year    = {2005},
  doi     = {10.1016/j.ipl.2005.02.013}
}

@article{Bae,
  author  = {Sang Won Bae},
  title   = {On the minimum-area rectangular and square annulus problem},
  journal = {Computational Geometry},
  volume  = {92},
  pages   = {101697},
  year    = {2021},
  doi     = {10.1016/j.comgeo.2020.101697}
}
